\PassOptionsToPackage{numbers,sort&compress}{natbib}
\IfFileExists{elsarticle.cls}{%
  \documentclass[final,5p,times,twocolumn]{elsarticle}%
  \newcommand{\ElsFallback}{0}%
}{%
  \documentclass[10pt,a4paper,twocolumn]{article}%
  \newcommand{\ElsFallback}{1}%
}

\usepackage[T1]{fontenc}
\usepackage{lmodern}
\usepackage[utf8]{inputenc}
\usepackage{amsmath,amssymb,amsthm}
\usepackage{booktabs,array,tabularx,multirow}
\usepackage{graphicx}
\usepackage[table]{xcolor}
\usepackage{microtype}
\usepackage[font=small,labelfont=bf,labelsep=period,skip=5pt,margin=0pt]{caption}
\usepackage{tikz}
\usetikzlibrary{arrows.meta,positioning,calc,decorations.pathreplacing}
\definecolor{searchc}{HTML}{EB6834}
\definecolor{seqc}{HTML}{2A78D6}
\definecolor{seqhw}{HTML}{1BAF7A}
\definecolor{linkc}{HTML}{1F4E8C}
\definecolor{rowhl}{HTML}{EEF3FA}
\usepackage[colorlinks=true,linkcolor=linkc,citecolor=linkc,urlcolor=linkc]{hyperref}
\DeclareRobustCommand{\yes}{\tikz[baseline=-0.6ex]\fill[black!85] (0,0) circle (2.7pt);}
\DeclareRobustCommand{\partly}{\tikz[baseline=-0.6ex]\draw[black!85,line width=0.7pt] (0,0) circle (2.5pt);}
\newcommand{\no}{\textcolor{black!40}{--}}
\newcommand{\note}[1]{\,{\scriptsize\color{black!65}#1}}

\if\ElsFallback1
  \usepackage{natbib}
  \usepackage[a4paper,top=2.4cm,bottom=2.4cm,left=1.6cm,right=1.6cm,columnsep=0.6cm]{geometry}\usepackage{mathptmx}
  \usepackage{fancyhdr}
  \fancypagestyle{plain}{\fancyhf{}%
    \fancyfoot[L]{\footnotesize\itshape Preprint submitted to Future Generation Computer Systems}%
    \fancyfoot[R]{\footnotesize\itshape \thedraftdate}}
  \newcommand{\thedraftdate}{18 December 2026}
  \newenvironment{frontmatter}{}{\vspace{4pt}\noindent\rule{\textwidth}{0.4pt}\par\vspace{6pt}}
  \makeatletter
  \def\@authlist{}\def\@addrlist{}
  \renewcommand{\author}[2][]{\ifx\@authlist\@empty\g@addto@macro\@authlist{#2\textsuperscript{#1}}%
    \else\g@addto@macro\@authlist{, #2\textsuperscript{#1}}\fi}
  \newcommand{\address}[2][]{\g@addto@macro\@addrlist{\textsuperscript{#1}#2\par}}
  \newcommand{\corref}[1]{\textsuperscript{*}}\newcommand{\ead}[1]{}\newcommand{\cortext}[2][]{}
  \renewcommand{\maketitle}{\thispagestyle{plain}%
    \begin{center}{\LARGE\bfseries\@title\par}\vspace{12pt}{\large\@authlist\par}\vspace{4pt}%
    {\small\itshape\@addrlist}\end{center}\vspace{6pt}}
  \makeatother
  \renewenvironment{abstract}{\noindent\rule{\textwidth}{0.4pt}\par\vspace{6pt}\noindent{\bfseries Abstract}\par
    \vspace{3pt}\noindent\ignorespaces}{\par}
  \newenvironment{keyword}{\par\vspace{6pt}\noindent{\itshape Keywords:} }{\par}
  \newcommand{\journal}[1]{}
  \newcommand{\sep}{\unskip\ \textperiodcentered\ }
\fi

\newcommand{\prov}[1]{#1}
\newcommand{\plan}[1]{}

\newenvironment{provblock}{\par}{\par}

\theoremstyle{plain}
\newtheorem{proposition}{Proposition}

\theoremstyle{definition}
\newtheorem{definition}{Definition}

\journal{Future Generation Computer Systems}

\if\ElsFallback0 \fi
\begin{document}

\begin{frontmatter}

\title{Search or Sequence? Hardware Advantage of Proof of Work and Verifiable Delay Functions in Consensus}
\author[a]{Homayoun Maleki\corref{cor1}}
\ead{h.maleki@deusto.es}
\author[a]{Nekane Sainz}
\ead{nekane.sainz@deusto.es}
\author[a]{Jon Legarda}
\ead{jlegarda@deusto.es}
\author[b]{Igor Santos-Grueiro}
\ead{igor.santosgrueiro@unir.net}
\cortext[cor1]{Corresponding author.}
\address[a]{DeustoTech, University of Deusto, Bilbao, Spain}
\address[b]{International University of La Rioja (UNIR), Logro\~no, Spain}
\if\ElsFallback1 \maketitle\fi

\begin{abstract}
\prov{Consensus weighted by computation gives power to whoever computes most. Money turns into such power through two
channels: it buys more devices under any kind of work, and specialized hardware multiplies what each dollar buys. The
multiplier depends on the kind of work. In proof of work, a search, any number of chips can share one puzzle. In a
verifiable delay function (VDF), a sequence, each step needs the previous one, so extra hardware cannot finish it
sooner. We examine what this choice means for who can take part in consensus and how power concentrates. We classify
existing consensus designs as searches or sequences, define an advantage ratio of the best hardware over an ordinary
core, show that it grows with the hardware under a search but is capped under a sequence whose input is fixed for each
identity, and measure it on public data. Under proof of work, the best machines are about a million times more
cost-effective; under a VDF, 2 to 8 times. A dedicated VDF chip built in 2023 is only about three times faster than the
best processor, as predicted. Hence, in a proportional contest with a deadline, a laptop people already own stays
competitive under a VDF but not under proof of work, and a pool can no longer merge its members' work on one
evaluation. A sequence does not stop money from buying more machines, but it largely stops specialized hardware from
multiplying it, which pushed ordinary computers out of proof of work.}
\end{abstract}


\end{frontmatter}

\section{Introduction}\label{sec:intro}

\begin{provblock}
A permissionless consensus protocol cannot count people, so it counts something that is costly to obtain, most often
computation: whoever computes more has more say. Bitcoin was meant to give one vote per processor: ``proof-of-work is essentially
one-CPU-one-vote''~\citep{nakamoto2008bitcoin}. Today one mining machine casts the votes of more than a hundred million
processor cores, ordinary computers no longer take part in mining, and in the month to mid-December 2026 four pools produced about \prov{70\%} of the
blocks~\citep{mempool2026pools}. Money alone does not explain this. A participant who buys a thousand laptops gains the
say of a thousand laptops, as it would under any rule that counts resources, and the other laptops would still count.
What pushed them out was something else: on a mining machine, a dollar buys about a million times more work than on a
processor core (Section~\ref{sec:measure}).

Power can therefore concentrate through two channels, and this paper rests on keeping them apart. The first is easy to
see: money buys more devices. It works the same under any kind of work, and how much power it buys is set by the
protocol's own rules, for example by how much it costs to make and keep an identity. The second is easier to miss:
specialized hardware changes how much work each dollar buys. If the best hardware does a million times more work per
dollar than an ordinary computer, a dollar spent on it weighs as much as a million dollars spent on ordinary computers,
and no rule that charges work can undo that, because the rule is paid in the same work. How far this multiplier can
grow is not set by the protocol's rules but by the kind of work the protocol charges. This paper is about the second
channel.

Here the two ways of charging computation part. Proof of work is a \emph{search}: participants try different nonces
until one of them gives a hash below a target. Every trial is independent, so any number of chips can work on the same
puzzle, and every chip added brings the solution sooner~\citep{nakamoto2008bitcoin}. A verifiable delay function (VDF) is
a \emph{sequence}: a chain of steps in which each step needs the result of the previous one~\citep{boneh2018vdf}. Extra
hardware cannot finish one evaluation sooner; it can only run more evaluations side by side. Under a search, the
multiplier can grow with every hashing circuit a manufacturer puts on a chip; under a sequence, it is held back by how
fast one step can be made. This is the gap that a decade of ASIC-resistant puzzles, such as memory-hard functions, has
tried to narrow; making each trial need more memory changes the size of a lane, not the fact that trials can be shared.
A few protocols have proposed to build consensus on
VDFs~\citep{long2019vdp,jiang2026povd,xiong2025povf,bic2026}, but the direction is young, and what it would change has
not been worked out. This paper works it out, before such protocols are deployed.

Earlier work touches on the question only in passing. Buterin noted that a VDF ASIC would gain far less than a Bitcoin
ASIC, because Bitcoin's speed-up comes largely from parallelization~\citep{ethresearch2018vdfattacks}, and Ryan argued
that in a VDF race only faster hardware helps~\citep{ryan2018notpow}. Surveys note that puzzles which can be
parallelized let computing power grow with the scale of hardware~\citep{dikshit2025sok,posw2026survey}, and the
VDF-based proposals expect to avoid the outcome of proof of work~\citep{long2019vdp,jiang2026povd,xiong2025povf}. These
remarks are informal and scattered. Models of mining competition take a miner's power to be proportional to its
hardware and study how mining concentrates~\citep{arnosti2022mgmt,capponi2023mining}, without asking how the kind of
work changes what hardware buys. A recent model of Nakamoto consensus with several resources, as in Chia, counts the speed of a sequential
computation as one of them and asks how the rule for choosing between competing chains should weigh the resources to
stay secure~\citep{baig2025multiple}; how much of that speed better hardware can buy lies outside its question. The speed ratio between the best and an
ordinary device has been reported, but in time only: as a bound in one protocol~\citep{han2020randchain} or as a
parameter of a cost bound~\citep{bic2026}. No work states precisely what distinguishes a search from a sequence,
measures what each lets better hardware buy, and follows the difference into consensus.

We do this with one tool: an advantage ratio, the cost of one unit of rewarded work on an ordinary processor core
divided by its cost on the best hardware, measured in money, energy and time. It says how many ordinary devices one of
the best is worth in the contest, and because it is taken per unit of rewarded work, it puts a hash puzzle and a VDF on
one scale. We show what better hardware buys under each kind of work, measure the ratio from public data and our own
runs, test a prediction it makes, and draw the consequences for consensus: what a sequence changes, and what it does
not.
\end{provblock}

\paragraph{Central question}
When consensus power is bought with computation, what does the difference between a search and a sequence change in
the way hardware turns into consensus power, and what does it leave unchanged?

\paragraph{Contributions}
\begin{provblock}
\begin{itemize}
  \item \textbf{C1, search or sequence} (Section~\ref{sec:decomp}). We show that what better hardware buys is
  decided not by the cryptographic primitive but by the unit of work the protocol rewards: whether one such unit can be
  shared by many lanes of hardware at once. A search and a sequence are the two ends; a chain of hashes can be a
  sequence, and a lottery over VDF outputs a search. Placing existing designs in the two classes (Table~\ref{tab:class})
  shows which of them a sequence actually protects, and where one of them, PoVD, is in its base form a search over sequences (Proposition~\ref{prop:lanes}).
  \item \textbf{C2, an advantage ratio} (Section~\ref{sec:A}). We define the ratio for any kind of work and for three
  measures of cost, money, energy and time, so that it can be measured from public data.
  \item \textbf{C3, what better hardware buys} (Section~\ref{sec:decomp}). Under a search, better hardware buys speed by
  adding lanes, and it can run each lane at the lowest energy per operation. Under a sequence, more lanes only run more
  evaluations side by side: the time advantage is capped by the speed of one step, and on a given chip technology that
  speed costs energy. Energy and money are bounded only if the protocol sets a deadline.
  \item \textbf{C4, measurements and a test} (Section~\ref{sec:measure}). We measure the ratio for Bitcoin's hash puzzle
  and a class-group VDF, follow it back to 2009, and test a prediction that data could refute: from circuits published
  in 2022, the sequence puts a ceiling on dedicated VDF hardware, and the chip deployed in 2023 lies below it.
  \item \textbf{C5, consequences for consensus} (Section~\ref{sec:consequences}, Table~\ref{tab:changes}). We show
  when ordinary owners keep the power. In a proportional contest, people who take part with devices they already own
  stay exactly when the hardware advantage is smaller than the advantage of owning, and then hold all the power until
  the reward exceeds what it costs to match them (Proposition~\ref{prop:owners}). Proof of work fails this test by more
  than four orders of magnitude; a VDF passes it. We also show what a sequence changes for spending and for pools, and
  what it leaves unchanged: money still buys more devices, and the protocol must keep the contest proportional.
\end{itemize}
\end{provblock}

\paragraph{Message}
\prov{Under proof of work, a dollar buys about a million times more work on the best mining machines than on an
ordinary processor core. Under a VDF, it buys 2 to 8 times as much, and the dedicated chip in use since 2023 finishes
an evaluation 6 to 13 times sooner, below the predicted ceiling. A laptop that people already own can therefore stay in
a VDF-based contest, and matching 10{,}000 such owners costs a newcomer about \$113 an hour instead of a hundredth of a
cent. A sequence closes the second channel; the first, money, is left to the protocol, which must make identities costly
and keep the contest proportional. For consensus meant to stay open to the devices people already own, the results favour sequential work.}

\prov{Section~\ref{sec:related} reviews related work. Section~\ref{sec:A} defines the advantage ratio,
Section~\ref{sec:decomp} shows what better hardware buys under a search and under a sequence, Section~\ref{sec:measure}
gives the values, and Section~\ref{sec:consequences} draws the consequences for consensus. Section~\ref{sec:discussion}
discusses protocol design, and Section~\ref{sec:limitations} the limitations.}

\section{Background and Related Work}\label{sec:related}

\begin{provblock}
\paragraph{Proof of work and pools}
Proof of work weights participants by the trials they perform~\citep{nakamoto2008bitcoin}. Because trials are
independent, miners can combine them: in a pool, all members search for the same block, and the pool shares the reward
among them, so that each member receives a small, regular income instead of a rare, large
one~\citep{cong2021pools}. The resulting concentration of block production in a few pools has been
measured~\citep{romiti2019pools}, as has the concentration of mining power and of the network in Bitcoin and
Ethereum~\citep{gencer2018decentralization}. Nonoutsourceable
puzzles make such coalitions harder by letting any member steal the reward~\citep{miller2015nonoutsourceable}; we ask
instead what a pool can merge when the work is a sequence.

\paragraph{Sequential work and its hardware}
Work that cannot be parallelized was first proposed for time-lock puzzles, which encrypt a message so that it can be
opened only after a chain of modular squarings~\citep{rivest1996timelock}. Proofs of sequential work let anyone check
quickly that a long chain of hash evaluations was computed~\citep{mahmoody2013posw}, and Cohen and Pietrzak~\citep{cohen2018simple} proposed them, together with proofs of space,
as a cheaper and more ecological substitute for proof of work in blockchains. VDFs require a prescribed number of sequential steps and are quick to verify~\citep{boneh2018vdf,wesolowski2019efficient,pietrzak2019simple};
see~\citep{posw2026survey} for a survey of proofs of sequential work. A VDF is secure only if no one can perform one
step much faster than the evaluator the protocol assumes. To find out how fast one step can be made, an open hardware
competition for modular squaring was held~\citep{vdfalliance2019fpga}, and low-latency chip designs for class groups
have been published~\citep{zhu2022lowlatency,zhu2023squaring}. For randomness beacons, the ratio between the fastest
and an honest evaluator, $A_{\max}$, is fixed as a design assumption~\citep{drake2018minimal,ethresearch2018vdfattacks}.
This line of work asks how fast one step of a sequence can be made; it does not compare a sequence with a search.

\paragraph{VDFs in consensus}
Several protocols use sequential work to select block producers. Long and Wei~\citep{long2019vdp} combine stake with a verifiable delay
puzzle and weight participants by stake times solver speed. PoVD draws a delay per miner and studies fork rate and energy
on one machine, assuming equal speeds~\citep{jiang2026povd}. RandChain derives a sequential puzzle from the last block
and the node's identity, so that mining cannot be parallelized, and bounds the speed advantage of the fastest processor
at about five times through clock frequency~\citep{han2020randchain}. Delay towers bind chains of VDF
outputs to a node and cap their growth per epoch to absorb differences in hardware~\citep{motepalli2022delay}; PoVF
argues that a node keeps at most as many identities as it has cores~\citep{xiong2025povf}. Chia combines proofs of space~\citep{dziembowski2015pos}
with VDFs computed by the fastest available evaluators~\citep{cohen2019chia}. Sprints interleaves a proof of delay with
proof of work to lower its carbon footprint, and models an adversary whose delay is computed faster~\citep{mirkin2024sprints}. These works design protocols; none of them measures how far better
hardware gets ahead under the two kinds of work.

\paragraph{Hardware advantage and decentralization}
Bitcoin hardware moved from processors to GPUs, FPGAs and ASICs within a few years~\citep{taylor2017evolution}.
ASIC resistance tries to narrow the gap between dedicated hardware and ordinary
processors~\citep{biryukov2016egalitarian}, for example with memory-hard functions such as
Argon2~\citep{biryukov2016argon2}. Memory hardness raises the cost of each trial, but the trials remain independent, so
in our terms such work is still a search. Ren and Devadas~\citep{ren2017bandwidth} define the energy advantage of an ASIC over a CPU
and design functions that reduce it. Kwon et al.~\citep{kwon2019impossibility} show that full decentralization is impossible without
a non-delegable or non-divisible resource and leave open whether such a resource exists; we return to this question in
Section~\ref{sec:discussion}. Proof of elapsed time enforces waiting with trusted hardware instead of
computation, and its security rests on that hardware not being compromised~\citep{chen2017poet}; it lies outside our
question, which concerns power bought with computation.

\paragraph{Mining economics and resource models}
Competition models explain concentration in proof of work through asymmetric costs and economies of
scale~\citep{arnosti2019itcs,arnosti2022mgmt}, capacity constraints~\citep{capponi2023mining} and races in research and
development~\citep{alsabah2021pitfalls}; they take mining power to be additive in hardware, and they study miners who buy hardware for mining. We add participants whose
hardware is already paid for, and Proposition~\ref{prop:owners} extends the cost-asymmetry argument of
Arnosti and Weinberg~\citep{arnosti2019itcs} to them. Baig et al.~\citep{baig2025multiple} treat
space, sequential speed and parallel work as resources of Nakamoto consensus and characterise the chain-weight functions
that are secure against private double-spending; they do not study how hardware turns into each resource. Work on the
cost of identities over time uses the speed ratio of one VDF evaluation as a parameter of a bound~\citep{bic2026}.
Table~\ref{tab:novelty} summarises the position of this paper.
\end{provblock}

\begin{table*}[!t]
\centering
\caption{Related work compared with this paper. \emph{Hardware gap}: how much better the best hardware performs than an
ordinary processor. \yes~studied; \partly~present but not analysed; \no~absent. The small notes say in what form.}\label{tab:novelty}
\footnotesize
\setlength{\tabcolsep}{3pt}
\renewcommand{\arraystretch}{1.18}
\begin{tabularx}{\textwidth}{@{}>{\raggedright\arraybackslash}p{0.175\textwidth}*{6}{>{\raggedright\arraybackslash}X}@{}}
\toprule
Work & PoW and VDF compared & Hardware gap quantified & Gap in energy or money & Speed, price separated & Effect on power & Measured \\
\midrule
Baig et al.~\citep{baig2025multiple} & \yes\note{security} & \no & \no & \partly\note{qualitative} & \no & \no \\
Arnosti, Weinberg~\citep{arnosti2019itcs} & \no & \no & \no & \no & \yes\note{PoW} & \no \\
Capponi et al.~\citep{capponi2023mining} & \no & \no & \no & \partly\note{efficiency, capacity} & \yes\note{PoW} & \partly\note{calibrated} \\
Alsabah, Capponi~\citep{alsabah2021pitfalls} & \no & \no & \no & \no & \yes\note{R\&D, PoW} & \partly\note{calibrated} \\
Ren, Devadas~\citep{ren2017bandwidth} & \no & \partly & \partly\note{energy, memory-hard} & \no & \no & \no \\
Long, Wei~\citep{long2019vdp} & \partly\note{conceptual} & \partly\note{speed in weight} & \partly\note{energy asserted} & \no & \partly\note{speed-weighted stake} & \no \\
PoVD~\citep{jiang2026povd} & \yes\note{fork rate} & \no & \partly\note{energy, one machine} & \no & \no & \yes \\
PoVF~\citep{xiong2025povf} & \partly\note{qualitative} & \no & \partly\note{not measured} & \no & \partly\note{equal nodes} & \partly\note{testbed} \\
Buterin, Drake~\citep{ethresearch2018vdfattacks,drake2018minimal} & \partly\note{informal} & \partly\note{attacker speed-up} & \no & \partly\note{parallelization} & \no & \no \\
Ryan~\citep{ryan2018notpow} & \partly\note{informal} & \no & \no & \no & \partly\note{fastest wins} & \no \\
RandChain~\citep{han2020randchain} & \yes\note{qualitative} & \partly\note{bound $\approx5\times$} & \no & \no & \partly\note{similar processors} & \partly\note{simulated} \\
Vixify~\citep{vixify2020} & \partly\note{qualitative} & \no & \no & \no & \partly\note{winner-take-all} & \partly\note{prototype} \\
Sprints~\citep{mirkin2024sprints} & \partly\note{PoW with delay} & \partly\note{delay speed-up} & \partly\note{carbon model} & \no & \partly\note{small miners} & \yes \\
Delay towers~\citep{motepalli2022delay} & \partly\note{qualitative} & \no & \partly\note{not measured} & \no & \partly\note{cap on growth} & \yes \\
BIC~\citep{bic2026} & \yes\note{time only} & \partly\note{speed gap in a bound} & \partly\note{cost of the bound} & \no & \partly\note{attacker share} & \yes \\
\midrule
\rowcolor{rowhl}\textbf{This paper} & \yes & \yes & \yes & \yes & \yes & \yes \\
\bottomrule
\end{tabularx}
\end{table*}

\section{The Advantage Ratio}\label{sec:A}

\begin{provblock}
A consensus protocol rewards participants for units of work: one solved puzzle, or one finished evaluation. We call
the unit it rewards one participant for in one window a \emph{goal unit}. For a hash puzzle with success probability $p$ per trial, the goal unit is one solution,
which takes $1/p$ trials in expectation. For a VDF of delay $t$, it is one evaluation, which takes $t$ dependent steps.
One hash and one squaring are very different operations, so comparing hardware per hash or per squaring says little
about consensus; we compare it per goal unit, the thing the protocol actually rewards. A solved puzzle and a finished
evaluation are themselves not comparable, and we never compare them. The advantage ratio below compares two devices
doing the \emph{same} work, so the size of the goal unit, $1/p$ trials or $t$ squarings, cancels: what remains is a
pure number, how many times more work the best hardware does for the same time, money or energy. It is these numbers,
one for each kind of work, that we compare.

\begin{definition}[Device]\label{def:device}
A \emph{device} is a unit of hardware that can be bought or rented as a whole: one machine, one card, one rented core.
$H$ is the set of devices available at a stated date.
\end{definition}

\begin{definition}[Cost of a goal unit]\label{def:cost}
Let $W$ be a kind of work and $h$ a device. The cost of a goal unit of $W$ on $h$ is measured in time, energy or money.
In time, $K_t(h,W)$ is the latency: the least expected time from the moment the input of a goal unit is known until $h$
outputs it. In energy and money, $K_e(h,W)$ and $K_\$(h,W)$ are the least expected energy and money that $h$ spends per
goal unit when it runs at full use; money includes the price of the device spread over its useful life and the energy at
a stated price.
\end{definition}

\begin{definition}[Advantage ratio]\label{def:A}
Let $h_{\mathrm{ref}}$ be a reference device, and $H$ the set of devices of Definition~\ref{def:device}. For $x \in \{t, e, \$\}$, the advantage ratio of $W$ in time, energy or
money is
\[
A_x(W) = \frac{K_x(h_{\mathrm{ref}}, W)}{\inf_{h \in H} K_x(h, W)} .
\]
\end{definition}

In plain words, $A_\$ = 10$ means that a dollar spent on the best hardware buys ten times as much rewarded work as a
dollar spent on the reference device; $A_e = 10$ means the same for a joule, and $A_t = 10$ that the best device
finishes one goal unit ten times sooner. One device of the best hardware is thus worth about $A$ reference devices in
the contest. $A$ is a measured quantity, not a theorem: it depends on the date, growing when the best hardware improves and
shrinking when ordinary devices catch up.
It also depends on the reference device, which is a choice: a bound on what an attacker can gain takes the slowest
device the system supports; to describe who can take part, as here, we take an ordinary processor core
(Section~\ref{sec:measure}). The three measures can differ widely for the same work. A device can, for instance,
be much faster than the reference but expensive to buy, so that its advantage in money is far smaller than its
advantage in time. The energy measure follows the energy advantage
of an ASIC over a CPU that Ren and Devadas~\citep{ren2017bandwidth} define for memory- and bandwidth-hard functions; Definition~\ref{def:A}
applies it to any kind of work, sequential work included, and adds latency and money.
\end{provblock}

\section{What Better Hardware Buys: Search versus Sequence}\label{sec:decomp}

\begin{provblock}
Give a participant a thousand cores and two kinds of work. On a hash puzzle, the thousand cores try a thousand
different nonces at once, and the solution comes about a thousand times sooner. On a VDF, the cores have nothing to
share: each squaring waits for the one before it, so the evaluation takes as long as it would on one core. The thousand
cores are not wasted, though. They can run a thousand evaluations side by side, for a thousand identities. It is often
said that a VDF cannot be parallelized; more precisely, a sequence does not remove parallelism, it changes what
parallelism buys. Two quantities must therefore be kept apart: the
\emph{latency} of one goal unit, the time from the moment its input is known until it is output, and the
\emph{throughput}, the number of goal units output per unit of time. For a search, parallel hardware raises both: more
lanes find a solution sooner, and they also find more solutions per hour. For a sequence, parallel hardware raises only
the throughput (Fig.~\ref{fig:lanes}). Which of the two a protocol rewards therefore decides what money can buy: under a search,
both a sooner win and more wins; under a sequence, only more evaluations, for more identities, each at
the price of one more lane.

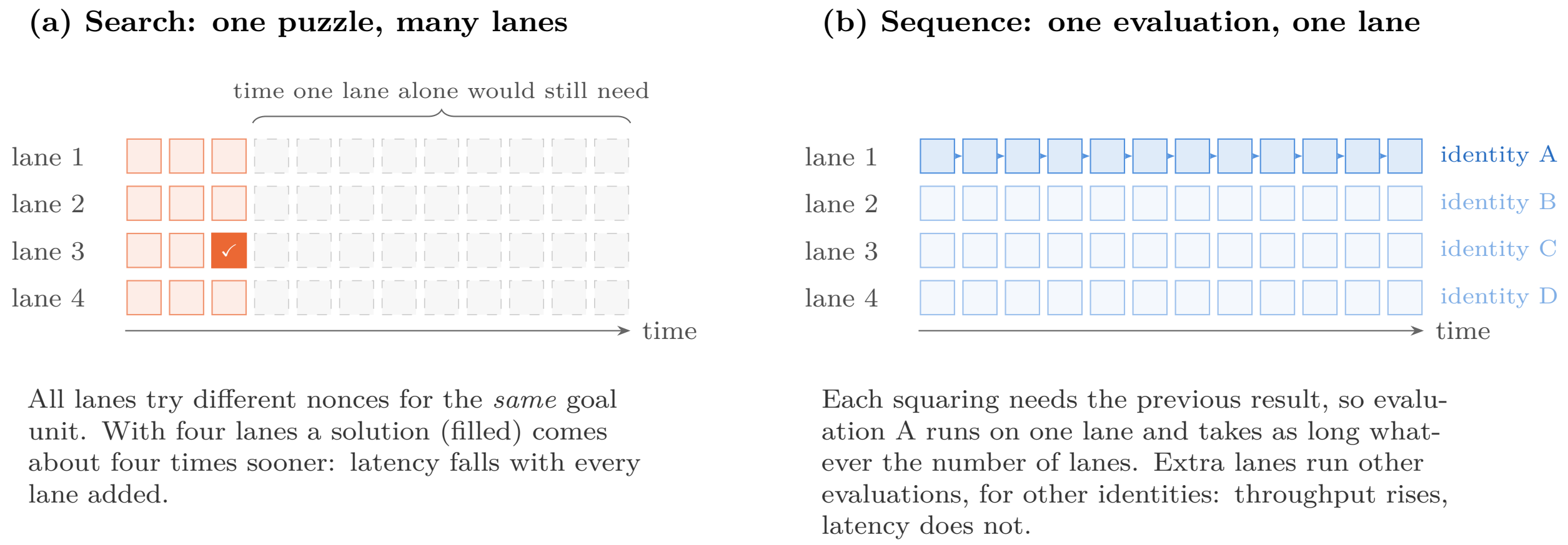
\begin{figure*}[t]
\centering
\begin{tikzpicture}[x=1cm,y=1cm,
  trial/.style={draw=searchc!70,fill=searchc!12,line width=0.4pt,minimum width=0.36cm,minimum height=0.36cm,inner sep=0pt},
  hit/.style={draw=searchc,fill=searchc,line width=0.5pt,minimum width=0.36cm,minimum height=0.36cm,inner sep=0pt},
  idle/.style={draw=black!20,fill=black!3,dashed,line width=0.3pt,minimum width=0.36cm,minimum height=0.36cm,inner sep=0pt},
  sq/.style={draw=seqc!80,fill=seqc!15,line width=0.4pt,minimum width=0.36cm,minimum height=0.36cm,inner sep=0pt},
  sqo/.style={draw=seqc!45,fill=seqc!5,line width=0.4pt,minimum width=0.36cm,minimum height=0.36cm,inner sep=0pt},
  lab/.style={font=\footnotesize,anchor=east,text=black!70},
  ttl/.style={font=\small\bfseries,anchor=west},
  captx/.style={font=\footnotesize,anchor=north west,text width=6.6cm,align=left,text=black!80}]
\node[ttl] at (-0.9,3.0) {(a) Search: one puzzle, many lanes};
\foreach \l in {1,...,4}{\node[lab] at (-0.05,{2.1-0.5*\l}) {lane \l};}
\foreach \l in {1,...,4}{
  \foreach \t in {1,...,3}{\node[trial] at ({0.45*\t},{2.1-0.5*\l}) {};}
  \foreach \t in {4,...,12}{\node[idle] at ({0.45*\t},{2.1-0.5*\l}) {};}}
\node[hit] (H) at (1.35,0.6) {};
\node[font=\tiny,text=white] at (H) {$\checkmark$};
\draw[-{Stealth[length=4pt]},black!60] (0.25,-0.25) -- (5.6,-0.25) node[right,font=\footnotesize,text=black!70]{time};
\draw[decorate,decoration={brace,amplitude=4pt},black!60] (1.6,1.95) -- (5.6,1.95)
   node[midway,above=4pt,font=\scriptsize,text=black!70]{time one lane alone would still need};
\node[captx] at (-0.9,-0.75) {All lanes try different nonces for the \emph{same} goal unit. With four lanes a solution
  (filled) comes about four times sooner: latency falls with every lane added.};
\begin{scope}[xshift=8.4cm]
\node[ttl] at (-0.9,3.0) {(b) Sequence: one evaluation, one lane};
\foreach \l/\who in {1/A,2/B,3/C,4/D}{\node[lab] at (-0.05,{2.1-0.5*\l}) {lane \l};}
\foreach \t in {1,...,12}{\node[sq] (a\t) at ({0.45*\t},1.6) {};}
\foreach \t [evaluate=\t as \n using int(\t+1)] in {1,...,11}{\draw[-{Stealth[length=2.6pt]},seqc!80,line width=0.4pt] (a\t.east) -- (a\n.west);}
\foreach \y in {1.1,0.6,0.1}{\foreach \t in {1,...,12}{\node[sqo] at ({0.45*\t},\y) {};}}
\node[font=\scriptsize,text=seqc!90!black,anchor=west] at (5.65,1.6) {identity A};
\node[font=\scriptsize,text=seqc!60,anchor=west] at (5.65,1.1) {identity B};
\node[font=\scriptsize,text=seqc!60,anchor=west] at (5.65,0.6) {identity C};
\node[font=\scriptsize,text=seqc!60,anchor=west] at (5.65,0.1) {identity D};
\draw[-{Stealth[length=4pt]},black!60] (0.25,-0.25) -- (5.6,-0.25) node[right,font=\footnotesize,text=black!70]{time};
\node[captx] at (-0.9,-0.75) {Each squaring needs the previous result, so evaluation A runs on one lane and takes as
  long whatever the number of lanes. Extra lanes run other evaluations, for other identities: throughput rises,
  latency does not.};
\end{scope}
\end{tikzpicture}
\caption{What more parallel hardware does under the two kinds of work. Each square is one step: a trial in (a), a
squaring in (b).}\label{fig:lanes}
\end{figure*}

\begin{definition}[Lane]\label{def:lane}
A \emph{lane} is the smallest part of a device that makes
progress on a goal unit of work $W$ on its own: one hash pipeline for a search, one squaring unit or one core for a
sequence. We assume that the lanes of a device are identical; a device with lanes of different kinds, such as a
processor with performance and efficiency cores, is treated as several devices, one per kind.
\end{definition}

\noindent Each device $h$ is described by four numbers; since its lanes are identical, the last three describe any one of them:
\begin{itemize}
  \item $u(h)$, its number of lanes;
  \item $\ell(h,W)$, the time one lane takes for one step of $W$ (one trial, or one squaring);
  \item $P(h)$, the power of one working lane: the power of the fully used device, net of its idle power, divided by
  $u(h)$;
  \item $\pi(h)$, the cost of one lane-second: the price of the device divided by $u(h)$ times its active lifetime,
  plus the electricity of one lane-second at a stated price.
\end{itemize}

A lane is a production line. In an ordinary processor each core is a lane, so a 24-core laptop has 24 lanes. In a
Bitcoin mining ASIC each small hashing circuit is a lane; a chip carries hundreds of them and a machine several chips, so
thousands of lanes. In dedicated VDF hardware each squaring unit is a lane; a squaring unit is large, so a chip carries few.

\begin{definition}[Search and sequence]\label{def:class}
A goal unit $W$ is a \emph{search} if it consists of independent trials, any one of which can complete it, so that
several lanes can work on the same goal unit at once. It is a \emph{sequence} if it consists of steps that each need the
output of the previous one, so that it advances on one lane at a time. A consensus design is classified by the work that
weighs its participants.
\end{definition}

\begin{table*}[!tbp]
\centering
\caption{Consensus designs placed in the two classes, by the work that weighs participants
(Definition~\ref{def:class}).}\label{tab:class}
\small
\renewcommand{\arraystretch}{1.1}
\begin{tabularx}{\textwidth}{@{}l>{\raggedright\arraybackslash}Xcl@{}}
\toprule
Design & Work that weighs participants & One goal unit on many lanes? & Class \\
\midrule
Bitcoin~\citep{nakamoto2008bitcoin} & hash trials & yes & \textcolor{searchc}{\textbf{search}} \\
Equihash~\citep{biryukov2016egalitarian} & memory-hard trials & yes & \textcolor{searchc}{\textbf{search}} \\
Sprints~\citep{mirkin2024sprints} & hash trials, between delays & yes & \textcolor{searchc}{\textbf{search}} \\
\addlinespace[2pt]
Chia~\citep{cohen2019chia} & storage; a VDF only paces blocks & -- & neither \\
\addlinespace[2pt]
Long, Wei~\citep{long2019vdp} & delay puzzle, times stake & no & \textcolor{seqc}{\textbf{sequence}} \\
RandChain~\citep{han2020randchain} & sequential steps, random number of them & no & \textcolor{seqc}{\textbf{sequence}} \\
PoVD~\citep{jiang2026povd} & squarings, number drawn per miner & yes$^{a}$ & \textcolor{searchc}{\textbf{search}}$^{a}$ \\
Delay towers~\citep{motepalli2022delay} & chains of VDF outputs per node & no & \textcolor{seqc}{\textbf{sequence}} \\
PoVF~\citep{xiong2025povf}, BIC~\citep{bic2026} & one VDF evaluation per identity & no & \textcolor{seqc}{\textbf{sequence}} \\
\bottomrule
\multicolumn{4}{@{}p{\textwidth}@{}}{\footnotesize $^{a}$Each candidate is a sequence, but in the base protocol a miner
can draw the delay of several candidate blocks and keep the one that gives the shortest next delay: a search over
sequences (Proposition~\ref{prop:lanes}(iii)). The optional commitment of~\citep{jiang2026povd} removes this choice and
makes the design a sequence.}
\end{tabularx}
\end{table*}

Definition~\ref{def:class} looks only at the goal unit: can several lanes work on the same goal unit at once, or not?
It does not ask which cryptographic primitive the design uses. Table~\ref{tab:class} places existing designs in the two
classes, and some cases show why the class, and not the primitive, is what matters. Making a search memory-hard changes the lane, not the class: each lane needs its own
memory, so a device carries fewer lanes, but one goal unit still splits across them and
the search argument below applies. A design that combines kinds of work is classified by the part that weighs
participants: Sprints contains a delay, but the delay only paces mining and the weight is a search; Chia contains a VDF,
but the VDF is a shared clock and the weight is storage. A sequence can also have a random length, as in RandChain and
PoVD. It remains a sequence as long as each identity gets one draw per round, as in RandChain, whose puzzle is derived
from the last block and the node's identity~\citep{han2020randchain}; extra lanes then buy more draws only by running
more identities. Where a participant can draw again, as when PoVD lets a miner try several candidate blocks to shorten
its next delay~\citep{jiang2026povd}, extra lanes buy extra draws, and the design becomes a search over sequences
(Proposition~\ref{prop:lanes}(iii)).

The following result states what extra lanes buy in each case; the next two paragraphs prove (i) and (ii).

\begin{proposition}[What lanes buy]\label{prop:lanes}
Let a device have $u$ lanes, and $\ell_{\min}$ be the least time of one step on any device in $H$.
\begin{enumerate}\renewcommand{\labelenumi}{\textup{(\roman{enumi})}}
  \item If the goal unit is a search, the device completes it about $u$ times sooner than one of its lanes alone, and
  the work sets no bound on $A_t$.
  \item If the goal unit is a sequence of $t$ steps whose input is fixed for each identity and round, no device
  completes it sooner than $t\,\ell_{\min}$, and $A_t \le \ell(h_{\mathrm{ref}},W)/\ell_{\min}$ for any number of
  lanes.
  \item If a participant may choose the input of its sequence among candidates, the number of steps $T$ of each
  candidate is known before it is evaluated, at the cost of one trial, and these numbers are independent and
  identically distributed, then $A_t$ is at most
  $\dfrac{\ell(h_{\mathrm{ref}},W)\,E[T] + \tau}{\ell_{\min}\,T_{\min}}$,
  where $T_{\min}$ is the least number of steps that $T$ takes and $\tau$ the time of one trial on $h_{\mathrm{ref}}$.
  When trials are short next to an evaluation, more lanes draw more candidates in the same time, the expected time of
  the goal unit falls, and $A_t$ can exceed the bound of (ii). Such a design is a search over sequences.
\end{enumerate}
\end{proposition}

\paragraph{Search: more lanes, sooner}
Let each trial of a hash puzzle succeed independently with probability $p$. With $k$ lanes, each testing a fresh nonce at
every step, the probability that none succeeds in a step is $(1-p)^k$, so the number of steps to the first success is
geometric with mean $1/(1-(1-p)^k)$, against $1/p$ for one lane: about $k$ times fewer steps whenever $kp \ll 1$,
which holds for any puzzle used in practice. For a device $h$, $K_t(h,W) \approx \ell(h,W)/(p\,u(h))$: the
latency of a goal unit falls in proportion to the number of lanes. A machine with a million lanes is about a million
times faster than one lane, and nothing in the puzzle stops a manufacturer from putting more lanes into a machine, so
the puzzle sets no ceiling on the time advantage $A_t$ of a search: it grows with the size of the device that money
buys.

\paragraph{Sequence: more lanes, not sooner}
Let a goal unit be one evaluation of $t$ squarings, each depending on the previous one, and let $\ell_{\min}$ be the
least time of one squaring on any device in $H$. Under the sequentiality assumption, that no algorithm computes the $t$
squarings faster than one after another, additional lanes can only start other evaluations: the $t$ squarings of one
evaluation run one after the other, each taking at least $\ell_{\min}$, so no device outputs the goal unit sooner than
$t\,\ell_{\min}$, however many lanes it has. The reference device needs $t\,\ell(h_{\mathrm{ref}},W)$, hence
\begin{equation}
A_t \le \frac{\ell(h_{\mathrm{ref}},W)}{\ell_{\min}} :
\label{eq:seqbound}
\end{equation}
the time advantage of the fastest device in existence can be no larger than the ratio of the times of one squaring on
the two.

The bound rests on three different things. The \emph{structure}: one evaluation does not get faster with more
lanes, so $A_t$ does not grow with the hardware bought, whatever the technology. The \emph{technology}: the value of
$\ell_{\min}$, the fastest step today; better chips can lower it, but only by making one step faster, not by adding
lanes. The \emph{market}: who can buy or rent the fastest hardware, and at what price. The sequentiality assumption
excludes algorithmic short cuts, such as computing the order of the group to skip most of the squarings.

\emph{Proof of (iii).} A device evaluates, once, the candidate with the fewest steps among those it has drawn, so its
expected time is that of the draws plus $\ell$ times the expected least $T$; since neither term is negative, it is at
least $\ell_{\min}\,T_{\min}$. The reference can draw a single candidate and evaluate it, in expected time
$\tau + \ell(h_{\mathrm{ref}},W)\,E[T]$, which bounds its least expected time from above; the ratio gives the bound.
Drawing is a trial, and trials split across lanes as in (i): in the time one lane draws $m$ candidates, a device with
$u$ lanes draws $u\,m$, and the expected least of $u\,m$ independent draws falls as $u$ grows, towards $T_{\min}$. When
this time is small next to an evaluation, the expected time of the goal unit falls with the number of lanes.
\qed

\paragraph{Energy and money}
The energy or money of a goal unit is the time it keeps a lane busy, times what one second of a lane costs; when two
devices are compared, only these two remain.

\emph{Energy.} One second of a lane costs $P(h)$ joules, so
\[
\frac{K_e(h_{\mathrm{ref}},W)}{K_e(h,W)} = \frac{\ell(h_{\mathrm{ref}},W)}{\ell(h,W)} \cdot \frac{P(h_{\mathrm{ref}})}{P(h)} :
\]
a device wins on energy by having faster lanes, or lanes that draw less power. A lane as fast as the reference but
drawing half the power does twice the work per joule.

\emph{Money.} One second of a lane costs $\pi(h)$ dollars, its share of the price of the device plus its electricity,
so
\[
\frac{K_\$(h_{\mathrm{ref}},W)}{K_\$(h,W)} = \frac{\ell(h_{\mathrm{ref}},W)}{\ell(h,W)} \cdot \frac{\pi(h_{\mathrm{ref}})}{\pi(h)} :
\]
a device wins on money by having faster lanes, or lanes that cost less per second. A cheap device can win on money even
when it is slower.
\end{provblock}

\begin{provblock}
\paragraph{Energy and money need a deadline}
Slowing down saves energy, and a sequence alone does not forbid it: a device ten times slower than the reference but a
hundred times more frugal spends ten times less energy per evaluation, down to the most efficient speed of its
technology. For consensus this matters because power follows goal units: a device that produces them more cheaply, even
slowly, buys more power with the same money. A deadline closes this door. If each evaluation must finish within its
round, only devices fast enough to finish in time qualify, and the advantage ratios are taken over them only; this is
why we assume such a deadline (Section~\ref{sec:consequences}).

Under a search a deadline would not help: many slow lanes can share one goal unit, so a device can always trade lane
speed for lower power and cost.

Chip physics explains why mining is so efficient. A chip, like a car, spends less energy per operation when it runs
slowly: a faster clock needs a higher voltage, and the energy of an operation grows with the square of the
voltage~\citep{sakurai1990alpha,dreslinski2010ntc}. A search can therefore run every lane slowly, at its most efficient
speed, and reach any throughput by adding lanes; mining chips do exactly this~\citep{magaki2016asicclouds}, down to
about 0.36\,V in a 7\,nm design~\citep{bonanzamine2022}, which is one reason why the energy advantage of proof of work
is so large. A sequence with a deadline cannot: each lane must be fast enough to finish in time, and a lane twice as
fast spends about four times as much energy per squaring. Under a sequence, speed and energy pull in opposite
directions.
\end{provblock}

\begin{figure*}[t]
\centering
\includegraphics[width=\textwidth]{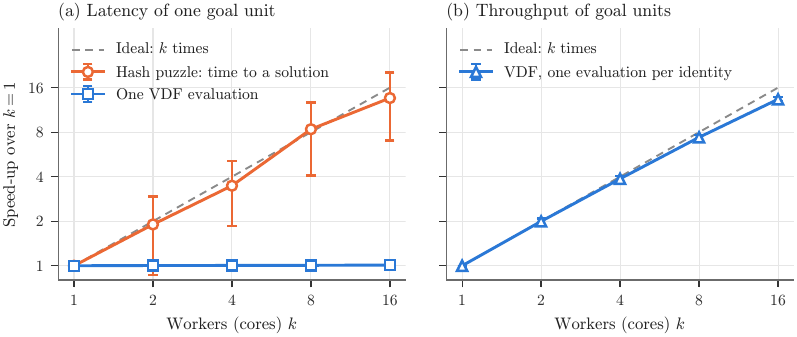}
\caption{Experiment E1 on one laptop processor: speed-up with $k$ workers, relative to $k=1$. (a) Latency of one goal
unit: the time to solve one hash puzzle falls about $k$-fold, while one VDF evaluation takes the same time for every $k$.
(b) Throughput: with one evaluation per identity, the number of evaluations completed per unit of time rises about
$k$-fold. Dashed lines: ideal speed-up $k$. 30 runs per $k$ for the hash puzzle and 10 for each VDF task. Error bars: 95\%
confidence intervals of the ratio of means (delta method, Student $t$ with Welch degrees of freedom); those of the hash
puzzle are wide because each solution time is a single geometric draw.}\label{fig:e1}
\end{figure*}

\begin{provblock}
\noindent\emph{Illustration.} Experiment E1 on our machine (Fig.~\ref{fig:e1}) shows both results
at work; it demonstrates the structure, it does not measure the advantage of any hardware. We ran the same tasks with $k = 1, 2, 4, 8, 16$ workers, each a separate
process, timed with \texttt{time.perf\_counter} from the moment all workers were ready (Windows~11, Python~3.14,
\texttt{chiavdf}~1.2.3). The hash puzzle used SHA-256 with a target of 22 leading zero bits; the workers searched
disjoint nonce ranges until the first found a solution. Its mean time to a solution fell by factors of $1.90$, $3.48$,
$8.38$ and $13.6$, close to the ideal line. One VDF evaluation, of $t = 499{,}037$ squarings with a 1024-bit
discriminant, runs in \texttt{chiavdf} as a single sequential \texttt{prove} call, so the extra workers take no part in
it: each run performed one evaluation however many workers were available, and its time stayed the same within $1\%$
for every $k$. And when each worker ran its own evaluation, for its own identity, the machine completed $2.00$,
$3.87$, $7.38$ and $13.35$ times as many evaluations per unit of time: more cores raised the throughput, not the
latency.
The processor has 8 performance and 16 efficiency cores; with 16 workers some ran on the slower efficiency cores, which
probably explains why the wall time of 16 parallel evaluations rose from $3.22$ to $3.85$\,s.
\end{provblock}

\section{Measured Advantage in Time, Energy and Money}\label{sec:measure}

\begin{provblock}
\subsection{Units and reference devices}
One hash trial is a double SHA-256 of an 80-byte header, as in Bitcoin. One VDF goal unit is one evaluation in a class
group with a 1024-bit discriminant, as implemented in \texttt{chiavdf}; where an absolute cost per evaluation is given,
we take $t = 499{,}037$ squarings, the delay of Experiment E1, chosen so that one evaluation took 3 to 5 seconds on our machine. No ratio in this
paper depends on $t$. Values are for November 2026, except cloud prices and pool shares, which are for December 2026.
The conclusions of this paper rest on time and money; energy values are estimates from published figures and are given
for completeness.

The reference device is one ordinary processor core. It squares at the median speed of the processors below for the
VDF, tests about $5.5\times10^6$ trials per second for proof of work, costs about \$0.018 per hour to rent, and draws
about 10\,W; the sources of these figures follow. For the VDF we take the speeds of ordinary processors from the public results of the Phoronix Test Suite
benchmark \texttt{pts/chia-vdf}, which runs the \texttt{chiavdf} squaring loop and reports squarings per
second~\citep{openbenchmarking2026chiavdf}. On 25 November 2026 the site held 343 public results with the assembly-optimized
implementation, the one a serious evaluator would use, and 368 with the plain C++ implementation, and listed average
speeds for the 61 and 66 processor models that have enough results. We use the assembly-optimized figures and report the plain ones as a
check. The infimum of Definition~\ref{def:A} is taken over the devices for which public figures exist; for the VDF we
report processors, the dedicated chip in use and published research designs separately. Our reference device is the median processor model, at about 176{,}000 squarings per second; the slowest model
in the data, at about 78{,}000, gives the upper end of each range. For proof of work we take the hardware from the mining hardware list of the Cambridge Bitcoin Electricity
Consumption Index, which gives the release date, hash rate and power of 189 devices from 2009 to
2026~\citep{cbeci2026hardware}. For one ordinary core we use the rate the same list gives for a six-core desktop
processor, 33\,MH/s, that is about $5.5\times10^6$ trials per second per core. This is a generous figure: our own
measurement with OpenSSL~3.5 on one core of a current laptop processor gave about $1.2\times10^6$ trials per second, so
the ratios below are, if anything, too small for proof of work.

\subsection{Time}
In time, the best processor finishes a VDF evaluation 2 to 4 times sooner than an ordinary core, the dedicated VDF chip
6 to 13 times sooner, and the best mining machine finishes a unit of proof of work more than a hundred million times
sooner. The details follow.

For the VDF, the fastest processor model in the data (AMD Ryzen 5 7600X) reaches about 310{,}000 squarings per
second~\citep{openbenchmarking2026chiavdf}, so $A_t \approx 1.8$ against the median model and $A_t \approx 4.0$ against
the slowest. The plain C++ results give nearly the same range, $1.6$ to $5.0$ (fastest about 271{,}000, median about
168{,}000, slowest about 54{,}000). As an independent check, we timed \texttt{chiavdf} on our own laptop (Intel Core
Ultra 9 275HX) for $t = 250{,}000$, $500{,}000$ and $1{,}000{,}000$, five runs each: the time grew linearly with $t$
($R^2 = 0.999$), at about 153{,}000 squarings per second including the generation of the proof, close to the median of
the public data.

Dedicated hardware for this VDF exists. Chia's ASIC timelords, built with a fabrication partner, have run on its
network since October 2023 and were sold to selected applicants at \$1{,}000 per unit~\citep{chia2023asic,chiadocs2026timelords}.
Each chip carries three VDF engines~\citep{chiavdf2026asic}; Chia expected 0.8 to $1.0\times10^6$ squarings per
second per engine, and operators' logs show about $1.02\times10^6$~\citep{chia2024asiclog}, with the same 1024-bit
discriminant as the processor data above. Against the median and slowest processors this gives $A_t \approx 6$ to 13;
against the fastest processor it is about 3, in line with Chia's own estimate of about four times its fastest
non-ASIC timelords of 2023~\citep{chiadocs2026timelords}. Published research designs claim more: a design for the squaring in class groups is reported as $9.1\times$ faster
than an optimized C++ implementation on an advanced CPU~\citep{zhu2023squaring}, and a 28\,nm design for the complete
evaluation as $3.6\times$ faster~\citep{zhu2022lowlatency}. Applied to the
fastest processor, these figures would put $A_t$ between about 6 (3.6 times the fastest, against the median) and 36
(9.1 times the fastest, against the slowest); they are syntheses,
not measured chips, and use a 2048-bit discriminant, whereas the processor data above use Chia's 1024-bit one; we
therefore use them only as speed-ups over software, not as absolute rates. The chip in use thus leads an ordinary core
by about an order of magnitude, and even the published designs by less than a hundred.

For hash puzzles the gap is of another size. The fastest mining machine in the list released by November 2026, the
Bitdeer SealMiner A4 Ultra Hydro, performs $886\times10^{12}$ trials per second~\citep{cbeci2026hardware}, about
$1.6\times10^8$ times as many as one ordinary core at $5.5\times10^6$; against our own measured core the ratio is about
$7\times10^8$. One machine thus does the work of more than a hundred million cores. Under a search this time ratio depends on how
much hardware counts as one device: a rack of machines bought together would multiply it. Under a sequence it does
not, because no amount of hardware finishes one evaluation sooner than its fastest step allows. The money and energy
ratios do not depend on the size of a device under either kind of work, so they are the ones to compare.

\subsection{Money}
In money, a dollar buys about a million times more work on a mining machine than on an ordinary core, but only 2 to 8
times more on the best VDF hardware.

On the cloud, one x86 vCPU costs about \$0.018 per hour at the spot price (c6a, us-east-1, 18 December 2026) and about
\$0.038 on demand~\citep{aws2026pricing}. Cloud providers charge about the same price per hour for a core whether it is fast or slow, so a
core that performs twice as many squarings per hour costs about half as much per evaluation. For the VDF on processors,
$A_\$$ is therefore close to $A_t$, that is, 2 to 4. For the dedicated chip, one engine costs about \$333 (\$1{,}000 for
three) and finishes an evaluation of $t = 499{,}037$ squarings in about half a second. Its lifetime and power are not
published; taking the 1.29 years of a mining machine~\citep{devries2021ewaste} and leaving out electricity, which favours
the chip, it costs about $4\times10^{-6}$ dollars per evaluation, against about $1.5\times10^{-5}$ and
$3.3\times10^{-5}$ for renting a median or slowest core. Its money advantage is thus about 4 to 8, and grows in
proportion to its lifetime. For
hash puzzles, we price a current machine, the Antminer S23 Hyd (580\,TH/s, 9.5\,J/TH~\citep{cbeci2026hardware}), at
the \$12{,}200 to \$15{,}500 asked by retailers in November 2026~\citep{s23retail2026}. Used for 1.29
years~\citep{devries2021ewaste}, with electricity at \$0.05 per kWh, it costs about $6.5$ to $8\times10^{-19}$
dollars per trial, purchase and electricity together. One rented core, at the spot price above and
$5.5\times10^6$ trials per second, costs about $9\times10^{-13}$ dollars per trial. The money advantage of the search is
therefore about $10^6$: a dollar spent on a mining machine buys about a million times as many trials as a dollar spent on
renting cores. With our own measured core rate, it would be about $6\times10^6$. Even a machine price twice as high would leave it of the order of $10^6$, since the purchase is about four fifths of
the cost per trial; a longer life lowers the cost per trial and raises the ratio.

\subsection{Energy (estimate)}
In energy, a joule buys about 200{,}000 times more work on the most efficient mining machine than on an ordinary core;
under a VDF the energy advantage of processors is at most their time advantage, and that of the dedicated chip is not
known. These are estimates from published figures, not measurements (Section~\ref{sec:limitations}).

From published figures, the most efficient mining machine in the list, the Antminer S23 XP Hyd, spends
$8.9\times10^{-12}$\,J per trial (8.9\,J/TH)~\citep{cbeci2026hardware}. One ordinary core drawing about 10\,W (the
rated 170\,W of a 16-core desktop processor~\citep{amd7950x}, divided by its cores) spends about $1.8\times10^{-6}$\,J
per trial at $5.5\times10^6$ trials per second, an energy advantage of about $2\times10^5$; with our own measured core
rate it would be about $9\times10^5$. For the VDF, the same 10\,W core spends about 30 to 130\,$\mu$J per squaring at 310{,}000 to 78{,}000 squarings per second; the
energy of dedicated VDF hardware is not published. Taking the same 10\,W for every processor makes $A_e$ equal to
$A_t$, 1.8 to 4; since a faster core of the same technology draws more power (Section~\ref{sec:decomp}), this is an
upper estimate. These figures compare hardware within each kind of work; they do not compare the total energy that proof of work
and a VDF-based protocol consume, which depends on protocol parameters and lies outside our question.

\subsection{A prediction and its test}\label{sec:prediction}
The bound~\eqref{eq:seqbound} can be turned into a prediction that data could refute. Under a sequence, a dedicated
chip can lead the fastest processor by at most the ratio of the processor's step time to the step time of the fastest
circuit for that step. In 2022, before any dedicated chip for this VDF was in use, the fastest published circuits put
this ratio at 3.6 for the complete evaluation and 9.1 for the squaring alone~\citep{zhu2022lowlatency,zhu2023squaring}.
Taking these speed-ups over software to hold at Chia's smaller discriminant, a prediction made with the data of 2022
would have been that a dedicated chip would finish an evaluation at most about 9 times sooner than the fastest processor, that is, at most about 16 times
sooner than the median processor of our data and 36 times sooner than the slowest. A chip far above this ceiling would
have refuted it, unless it rested on a faster circuit for the step. The chip that Chia put into use in October 2023
is about 3 times faster than the fastest processor in our data and about 4 times faster than Chia's own fastest
processors of 2023~\citep{chiadocs2026timelords}: below the ceiling, and close to the lower figure of 3.6. The margin
is of the same size as the attacker advantage of 10 that Ethereum's VDF design aimed for~\citep{drake2018minimal}.
Under a search no such ceiling exists. Section~\ref{sec:decomp} predicts instead that the advantage grows with the
lanes a device carries, and it did: the first Bitcoin ASICs of 2013 were about 200 times faster than the FPGAs of 2011,
and machines have kept adding lanes since (Fig.~\ref{fig:history}a).

\subsection{Over time}
Figure~\ref{fig:history} follows the time advantage back to 2009. For proof of work we take, for each year, the fastest
machine released that year in the hardware list~\citep{cbeci2026hardware}, whose processor, GPU and FPGA rows follow
Taylor~\citep{taylor2017evolution}, and divide its rate by that of the same
ordinary core. The advantage rose from about 1 for the processors of 2009 to about 30 for the first GPUs, about 150 for
FPGAs, $3\times10^4$ for the first ASICs in 2013, $2\times10^6$ for the Antminer S9 in 2016 and $1.6\times10^8$ in 2026:
more than eight orders of magnitude in seventeen years, and it is still growing as each new machine carries more lanes
on a newer process. The curve mixes specialization, process and the number of lanes; under a search every one of
these gains shortens a goal unit, whereas under a sequence only a faster step does. For a VDF, every point of Fig.~\ref{fig:history}a stays
below the ceiling of Section~\ref{sec:prediction}.

This contrast has a confound. The hardware race of proof of work was paid for by large mining rewards, while dedicated
VDF hardware has had far less money behind it, so a small VDF advantage alone does not show a ceiling. Two observations
separate the structure from the funding. The one dedicated VDF chip that has been funded and built, over several years
for Chia, landed below the ceiling predicted from circuits (Section~\ref{sec:prediction}). And on general-purpose
processors, where both kinds of work ride on the same research and development, the two kinds of gain grew at
different rates (Fig.~\ref{fig:history}b): from 2011 to 2021, the best single-thread performance of server processors
rose about 2.3 times, and their best throughput over all threads about 16 times~\citep{rupp2022trend}. A sequence can
use only the first; a search can use both.
\end{provblock}

\begin{figure*}[t]
\centering
\includegraphics[width=\textwidth]{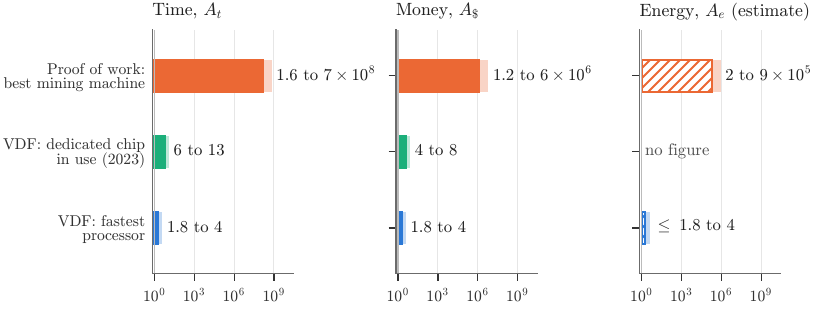}
\caption{Advantage ratio (Definition~\ref{def:A}) of the best hardware over one ordinary processor core in November 2026, in time, money and energy
(log scale). Dark bars: values against the reference core of Section~\ref{sec:measure}; light extensions: the upper
end of each range (for proof of work, against the slower core we measured ourselves; for the VDF, against the slowest
processor in the public data). Hatched bars: estimates from published figures, not measurements; for processors, energy assumes 10\,W per core for
all of them, an upper estimate. Money for the dedicated VDF chip assumes a 1.29-year
life and leaves out electricity; no energy figure is published for it.}\label{fig:A}
\end{figure*}

\begin{table*}[!tbp]
\centering
\caption{Advantage ratio (Definition~\ref{def:A}) of the best hardware over one ordinary core, November 2026. Ranges: against the reference
core and against the slower core or processor of Section~\ref{sec:measure}.}\label{tab:A}
\small
\renewcommand{\arraystretch}{1.15}
\begin{tabularx}{\textwidth}{@{}>{\raggedright\arraybackslash}Xccc@{}}
\toprule
Kind of work and best hardware & Time, $A_t$ & Money, $A_\$$ & Energy, $A_e$ (estimate) \\
\midrule
\textcolor{searchc}{\textbf{Search}}: Bitcoin hash puzzle, best mining machine & $1.6\times10^{8}$ to $7\times10^{8}$ & $1.2\times10^{6}$ to $6\times10^{6}$ & $2\times10^{5}$ to $9\times10^{5}$ \\
\addlinespace[2pt]
\textcolor{seqc}{\textbf{Sequence}}: class-group VDF, fastest processor & 1.8 to 4.0 & 1.8 to 4.0 & at most 1.8 to 4.0 \\
\textcolor{seqc}{\textbf{Sequence}}: class-group VDF, dedicated chip in use (Chia, 2023) & 6 to 13 & 4 to 8 & no figure \\
\textcolor{seqc}{\textbf{Sequence}}: class-group VDF, published research design & 6 to 36 & no price & no figure \\
\bottomrule
\end{tabularx}
\end{table*}

\begin{figure*}[t]
\centering
\includegraphics[width=\textwidth]{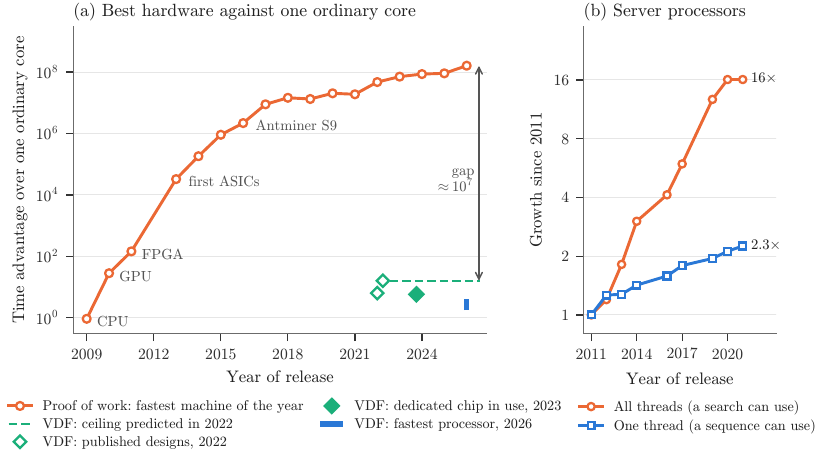}
\caption{(a) Time advantage of the best hardware over one ordinary core, by year of release (log scale). Proof of
work: fastest machine released each year in the Cambridge hardware list~\citep{cbeci2026hardware}, against
$5.5\times10^6$ trials per second. VDF, against the median processor of Section~\ref{sec:measure}: published designs of
2022~\citep{zhu2022lowlatency,zhu2023squaring}, scaled from the best processor software; the ceiling they predict for
dedicated hardware (Section~\ref{sec:prediction}); the dedicated chip in use since 2023~\citep{chia2023asic}; and the
fastest processor of 2026, against the median and slowest models. (b) Server processors, 2011 to 2021: best
single-thread SPECint and best SPECint times the number of threads, each relative to 2011~\citep{rupp2022trend}; the
second counts SMT threads and so overstates throughput somewhat.}\label{fig:history}
\end{figure*}

\section{Consequences for Consensus}\label{sec:consequences}

\begin{provblock}
Fig.~\ref{fig:A} compares one device with another; consensus is decided by many. Picture ten thousand people who
take part with the laptops and desktops they already own, and one newcomer who arrives with money and buys the best
hardware. Under proof of work, the newcomer matches them all for little more than a dollar a year. Under a VDF, the
same share costs it about \$990{,}000 a year. This section explains where that difference comes from, through four
questions: can the owners stay, what does the newcomer's money buy, what can a pool gather, and what does a sequence
leave as it was. Throughout, we assume that the protocol turns goal units into power in proportion: a
participant who produces twice as many goal units wins about twice as often. Proof of work does this, and so does the
geometric puzzle of~Long and Wei~\citep{long2019vdp}; Section~\ref{sec:discussion} returns to protocols that do not. We
also assume that consensus proceeds in rounds, and that an evaluation counts only if it finishes within its round;
Section~\ref{sec:decomp} shows why this matters.

\subsection{Who can stay}
An owner has already paid for its device, which it bought for other uses, so taking part costs it mainly electricity.
A newcomer who buys or rents the best hardware pays for the hardware and the electricity. The owner can stay only if
its electricity per goal unit costs less than the newcomer's whole cost per goal unit. The reason is competition: newcomers keep
entering as long as taking part pays them, and as they do, the reward for one goal unit falls towards what it costs them
to produce it. If that cost is below the owner's electricity, so is the reward, and the owner loses money on every goal
unit it produces. It is the first test a design for open participation must pass.

Proof of work fails it by more than four orders of magnitude. The electricity alone that one ordinary core burns for a
trial, about $2.5\times10^{-14}$ dollars, is more than 30{,}000 times what a current mining machine pays for a trial
with its purchase price included, $6.5$ to $8\times10^{-19}$. The comparison is made per trial, which gives the same cost ratio as per solved puzzle: both devices face the
same puzzle difficulty and therefore require the same expected number of trials. A laptop loses money before it starts, which is why
ordinary devices have left Bitcoin mining.

A VDF reverses the comparison. An ordinary core spends about $0.4$ to $0.9\times10^{-6}$ dollars of electricity per
evaluation of $t = 499{,}037$ squarings (median to slowest model, 10\,W, \$0.05 per kWh). Renting a core as fast as
the fastest processor costs about $8\times10^{-6}$ for the same evaluation, 9 to 21 times more, and the dedicated VDF
chip, at its 2023 price and the lifetime of Section~\ref{sec:measure}, about $4\times10^{-6}$ before electricity, 4 to
10 times more. Under a sequence, the cheapest way to produce an evaluation is to run a device one already owns; the
chip would undercut it only if it ran for more than about six years.

In a proportional contest this condition is also sufficient, and it fixes how much of the power the owners keep. Let the
owners together be able to produce $q$ goal units per hour, at an electricity cost $c_O$ per goal unit; let newcomers
produce goal units with the best hardware at a cost $c_P$ each; and let the protocol pay a reward $R$ per hour. Write
$D = q\,c_P$ for what it costs a newcomer to match all the owners.

\begin{proposition}[Who keeps the power]\label{prop:owners}
In a proportional contest that newcomers may enter freely, the owners take part only if $c_O < c_P$. If they do, no
newcomer enters while $R \le D$, and the owners hold all the power; for $R > D$ they hold the share $D/R$, or
$\sqrt{D/R}$ against a single newcomer. If $c_O \ge c_P$, the owners hold no power, whatever the reward.
\end{proposition}

\begin{proof}
When $X$ goal units are produced per hour, one more goal unit earns about $R/X$. Newcomers enter as long as $R/X$ exceeds
their cost, so while any of them is active $R/X = c_P$, that is, $X = R/c_P$. An owner works while its cost is below
$R/X$. If $c_O < c_P$ and newcomers are active, $R/X = c_P$ exceeds the owners' cost, so the owners use their whole
capacity and hold $q/X = q\,c_P/R = D/R$. If $R \le D$, their work alone keeps $R/X$ at or below $c_P$, no newcomer
gains by entering, and the owners hold all the power, even when a low reward leaves part of their capacity idle. If $c_O \ge c_P$, newcomers enter whenever
owners would profit, and push $R/X$ down to $c_P \le c_O$, below the owners' cost. A single newcomer facing the owners'
$q$ goal units maximises $R\,x/(x+q) - c_P\,x$, which gives $x = \sqrt{R\,q/c_P} - q$, positive only if $R > D$, and
leaves the owners $q/(q+x) = \sqrt{D/R}$.
\end{proof}

The condition $c_O < c_P$ compares the hardware advantage with the advantage of owning: the best hardware produces a goal
unit $A_\$$ times more cheaply than a rented ordinary core, while an owner pays only the electricity of that core, which
is $\Theta$ times less than its rent. Owners stay exactly when $A_\$ < \Theta$. With a core rented at \$0.018 per hour and
drawing 10\,W, $\Theta$ is about 37 at \$0.05 per kWh, 18 at \$0.10 and 12 at \$0.15. Proof of work, with
$A_\$ \approx 10^6$, fails this test unless electricity is almost free (below about $10^{-6}$ dollars per kWh), and
the owners keep no power at any reward. A VDF on processors, with $A_\$$ of 2 to 4, passes it at the prices above; only
at the dearest combination we test, \$0.30 per kWh and 20\,W per core, does $\Theta$ fall to about 3 and some owners
fail it (Section~\ref{sec:population}). For the dedicated chip the answer depends on how long it runs: counting its
purchase only, its $A_\$$ of 4 to 8 at a 1.29-year life stays below $\Theta$, but it grows in proportion to the
lifetime, to about 8 to 19 at three years and 14 to 32 at five, which exceeds $\Theta$ where electricity is expensive. The result extends that
of~Arnosti and Weinberg~\citep{arnosti2019itcs}, in which miners with lower costs take most of the market, to owners whose hardware is
already paid for.

\subsection{Ten thousand owners and one newcomer}\label{sec:population}
One device against the best hardware is the first test. The second is a whole network. We take 10{,}000 participants
who each own one ordinary processor, drawn from the 61 models of Section~\ref{sec:measure} in proportion to their
number of results, and who pay only electricity (10\,W per core, \$0.05 per kWh). One newcomer spends $D$ dollars per
hour on the best hardware: under a sequence it rents cores as fast as the fastest processor at the spot price; under a
search it buys mining machines (Antminer S23 Hyd, purchase spread over 1.29 years, plus electricity). Power is
proportional to goal units per second. Under a search we take each owner's hash rate in proportion to the single-core
speed of its processor in the VDF data, around $5.5\times10^6$ trials per second for the median; how this hash rate is
divided among the owners does not change what the newcomer must spend, which depends only on their total. Costs such
as cooling and maintenance are left out; they would raise only the newcomer's cost under a search. Twenty draws of the
population give the ranges below; the computation uses only these figures and takes about a second.

Figure~\ref{fig:population} shows the newcomer's share of power as it spends more. Under a search, it holds half of
the power for about $1.4$ to $1.7\times10^{-4}$ dollars per hour: about \$1.2 to \$1.5 a year buys as much hashing as all
10{,}000 owners together, and a ten-thousandth of one mining machine is enough. This is not the cost of attacking Bitcoin, whose
miners use the same machines; it is the cost of matching a network of ordinary computers, which is why such a network
cannot last under proof of work. Under a sequence the same half costs
about \$113 per hour, some \$990{,}000 a year, 700{,}000 to 800{,}000 times as much. Buying the dedicated VDF chip at
its 2023 price instead of renting cores would lower this to about \$56 per hour (1.29-year life, electricity left out),
still more than 300{,}000 times the search figure. The Nakamoto
coefficient, the smallest number of participants who together hold half of the power, tells the same story: when the
newcomer spends one dollar per hour, it is 1 under a search, the newcomer alone, and about 3{,}800 under a sequence.

The result does not hang on cheap electricity. Across every electricity price from \$0.03 to \$0.30 per kWh and every
core power from 5 to 20\,W, the condition of the previous subsection holds for none of the owners under a search and
for all of them under a sequence, except at the most expensive combination (\$0.30 per kWh and 20\,W), where it still
holds for about 98\% of them. The \$113 per hour is a price, not a wall: it says what power costs under a sequence, and
a newcomer who pays it gets its share. Proposition~\ref{prop:owners} says when it is paid: a newcomer enters only
if the protocol pays more than $D$ in rewards per hour. A network of 10{,}000 owners under a sequence keeps all the power
while its rewards stay below about \$113 per hour, and half of it up to about \$225; under proof of work it keeps none,
at any reward.

\begin{figure*}[t]
\centering
\includegraphics[width=\textwidth]{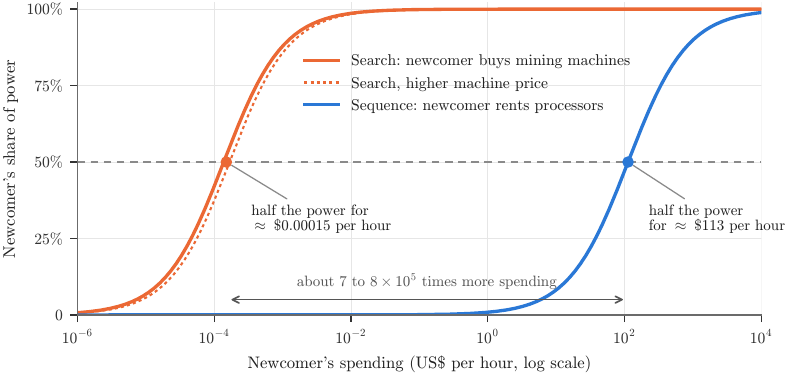}
\caption{Share of power held by one newcomer who spends $D$ dollars per hour on the best hardware, against 10{,}000
owners of ordinary processors drawn from the public benchmark data. Lines: median over 20 draws of the owners (the
spread between draws is narrower than the lines). The newcomer reaches half of the power at about $1.5\times10^{-4}$
dollars per hour under a search and about \$113 per hour under a sequence.}\label{fig:population}
\end{figure*}

\subsection{What money buys}
Under a search, money buys speed: more lanes shorten the time to a goal unit (Section~\ref{sec:decomp}), so every
dollar spent on hardware brings the next win sooner, and the best hardware is ahead by the orders of magnitude of
Fig.~\ref{fig:A}. Under a sequence, money buys quantity, not speed: more lanes run more evaluations side by side, for
more identities, but none of them finishes sooner than its fastest step allows (Section~\ref{sec:decomp}). The
two kinds of hardware are measured accordingly. Progress in VDF hardware is reported as nanoseconds per
squaring~\citep{vdfalliance2019fpga,zhu2023squaring}, the speed of one step; progress in mining hardware as hashes per
second per dollar and per joule.

\subsection{What an attack costs}
Each of the attacker's best devices does the work of about $A$ ordinary ones, so to match $N$ honest participants with
one ordinary device each, an attacker needs about $N/A$ of them, the bound established for a sequence
in~\citep{bic2026}. Under a sequence, with $A$ between 2 and 4, an attacker still needs a quarter to a half as many
devices as the honest participants own, and with the dedicated chip a thirteenth to a sixth. Under a search, one mining machine stands for more than a hundred million
ordinary cores. An honest majority of ordinary devices means something under a sequence; under a search it means almost
nothing.

\subsection{What a pool can merge}
In Bitcoin, four operators chose the content of about \prov{70\%} of the blocks in the month to mid-December
2026~\citep{mempool2026pools}, although the hardware behind those blocks belongs to many miners. They can, because under a
search a pool merges its members' chances in one race: all members work on the same block, their trials combine into one
goal unit, and the operator decides what the block contains. Under a sequence whose input is bound to each identity, a
pool loses that lever. It cannot split the dependent steps of one evaluation across lanes owned by several members, so
no member produces its goal unit sooner by joining. A pool can still share rewards~\citep{cong2021pools}, coordinate and
outsource; what it can no longer merge is progress on one evaluation.

\subsection{What a sequence does not change}
A sequence is not a cure, and its limits are as clear as its effects. It bounds the advantage of one device, not the
number of devices: money still buys lanes, each lane runs one evaluation for one identity, and a participant with more
money still holds more identities and more power. The attack count above grows in proportion to money under both kinds
of work; the sequence changes only the factor $A$, how much each dollar buys. Without a deadline, it does not bound the
energy and money advantage either (Section~\ref{sec:decomp}). And the
protocol must still turn goal units into power in proportion: a rule that rewards only the fastest evaluator would turn
a small speed advantage into control (Section~\ref{sec:discussion}). Table~\ref{tab:changes} sums up both sides.

\begin{table*}[!tbp]
\centering
\caption{What a sequence changes in consensus, compared with a search, and what it leaves unchanged.}\label{tab:changes}
\small
\renewcommand{\arraystretch}{1.18}
\begin{tabularx}{\textwidth}{@{}>{\raggedright\arraybackslash}p{0.3\textwidth}>{\raggedright\arraybackslash}X>{\raggedright\arraybackslash}X@{}}
\toprule
& \textcolor{searchc}{\textbf{Search}} (proof of work) & \textcolor{seqc}{\textbf{Sequence}} (VDF) \\
\midrule
\rowcolor{rowhl}\multicolumn{3}{@{}l}{\textbf{Changed by a sequence}} \\
Time advantage of one device & grows with the lanes bought & capped by the speed of one step \\
Energy per operation of faster hardware & the lowest available & rises with speed (Section~\ref{sec:decomp}) \\
Device people already own & priced out & stays in, on electricity alone \\
What a pool can merge & progress in one race & not progress on one evaluation \\
Spending to hold half the power (Section~\ref{sec:population}) & about \$0.00015 per hour & about \$113 per hour \\
\addlinespace[3pt]
\rowcolor{rowhl}\multicolumn{3}{@{}l}{\textbf{Not changed by a sequence}} \\
Number of devices money buys & unbounded & unbounded \\
Energy and money advantage & not bounded & bounded only with a deadline \\
Shared rewards and coordination & possible & possible \\
Proportional contest & given by the puzzle & must be kept by the protocol \\
\bottomrule
\end{tabularx}
\end{table*}
\end{provblock}

\section{Discussion}\label{sec:discussion}

\begin{provblock}
Section~\ref{sec:consequences} shows what a sequence can do for consensus. Whether a protocol gets it depends on three
choices that the sequence does not make by itself. This section takes them in turn, then looks beyond consensus.

\paragraph{Keep the contest proportional}
The consequences of Section~\ref{sec:consequences} assume that goal units turn into power in proportion. That is a
choice of the protocol, not a property of the sequence. VDF-based proposals often draw a delay for each participant and
let the first to finish win. If the delays are memoryless, that is, exponentially distributed as
in~Long and Wei~\citep{long2019vdp}, a participant who is twice as fast wins about twice as often, and the contest stays
proportional. If the delays are nearly the same for everyone, or if only the fastest evaluator counts, as for the VDF
in Chia~\citep{cohen2019chia,chiadocs2026timelords}, the fastest participant wins almost every time: the contest becomes
close to winner-take-all, and even a small $A_t$ hands most of the power to whoever owns the fastest hardware. This is
the regime in which a VDF race has been said to favour the fastest hardware~\citep{ryan2018notpow}, and the mechanism
is a known one in contest theory~\citep{jia2008ratio}. A small speed advantage protects participants only if the
protocol does not amplify it.

\paragraph{Make identities costly, because renting cuts both ways}
The property that keeps a sequence open to general-purpose hardware also makes that hardware easy to rent. A mining
ASIC is useful only for its puzzle, and renting enough of it to attack is limited by what exists; ordinary processors
can be rented from the cloud by anyone, by the hour. A VDF-based protocol therefore lowers the barrier to honest
participation and, in the same measure, to an attacker who rents processors for the duration of an attack. Its defence
is a cost per identity and per period, not the scarcity of hardware; without such a cost, the \$113 per hour of
Section~\ref{sec:population} is all that power costs.

\paragraph{Bind each evaluation to one identity}
A pool loses its lever only if each identity has its own input in each window; otherwise members can work on a shared
input and the pool regains what Section~\ref{sec:consequences} took away. A scheme in which every identity evaluates a
VDF on an input bound to its key and to a fresh beacon value in every window, before a shared deadline, meets all three
choices~\citep{bic2026}; the deadline also bounds the energy and money advantage (Section~\ref{sec:decomp}).

\paragraph{A partial answer to an open question}
Kwon et al.~\citep{kwon2019impossibility} show that full decentralization is impossible without a resource that cannot be divided
or delegated, and leave open whether one exists. A sequence answers half of the question: it cannot be divided within
one evaluation. The lanes that run evaluations, however, can still be bought, rented and spread over identities, so a
sequence is not a resource that stops money from buying power. It changes the exchange rate between money and power;
it does not remove it. In the same way, the tolerance of~Long and Wei~\citep{long2019vdp} to an adversary with up to a fraction
$1/(1+e)$ of the power, with $e$ Euler's number, comes from stake being usable on several forks at no cost~\citep{bagaria2019pos}, not from the
sequence.

\paragraph{Where else the ratio applies}
The advantage ratio is not tied to consensus; it applies wherever computation serves as a cost or as a delay. Pricing
functions against junk mail work only if a sender with better hardware does not pay much less per
message~\citep{dwork1992pricing}: that is $A_\$$ of the pricing function. Time-lock puzzles and VDF randomness beacons
are secure only if no one evaluates much faster than the honest party they
assume~\citep{rivest1996timelock,drake2018minimal}: that margin is $A_t$, so far assumed rather than measured. Password
hashing resists cracking only if dedicated hardware gains little per guess~\citep{ren2017bandwidth,biryukov2016argon2}:
that is $A_e$ or $A_\$$ of a search. In each case the classification of Section~\ref{sec:decomp} tells how the ratio
moves as hardware improves: under a search it grows with the number of lanes, under a sequence only with the speed of
one step. Followed over time, as in Fig.~\ref{fig:history}, the ratio also gives warning: a new dedicated chip shows
up as a jump in $A$, by orders of magnitude for the first Bitcoin ASICs and by about three for the VDF chip of 2023.
\end{provblock}

\section{Limitations}\label{sec:limitations}
\begin{provblock}
The limits of this study are of three kinds. \emph{Data.} The advantage ratio is measured, not proved, and depends on
the reference device and on the date; prices of mining machines, cloud prices and pool shares change quickly. The hash
rate of an ordinary core is taken from the hardware list~\citep{cbeci2026hardware}; our own OpenSSL measurement on a
current core is lower, so the ratios for proof of work are, if anything, understated. \emph{Estimates.} Energy values
are estimates from published figures, not measurements, because our processor throttled under load and cloud machines
expose no power sensors. For the dedicated VDF chip we have its speed and its 2023 price, but neither its lifetime nor
its power, so its money advantage rests on an assumed lifetime and its energy advantage remains open. In the population
calculation, the spread of hash rates across ordinary processors is taken from their relative speed in the VDF
benchmark, for lack of a public benchmark of SHA-256 per processor model. \emph{Models.}
The energy argument of Section~\ref{sec:decomp} is a first-order model of one chip technology: it ignores leakage, and lanes of different
technologies can differ in both speed and energy. All results for a sequence rest on the sequentiality assumption for
class-group VDFs: a parallel algorithm for repeated squaring, or a practical way to compute the order of the group,
could invalidate this assumption and with it the bound of Section~\ref{sec:decomp}. Experiment E1 ran on one laptop,
with workers not pinned to cores.
The consequences of Section~\ref{sec:consequences} assume a protocol that turns goal units into power in proportion,
and Proposition~\ref{prop:owners} takes the cost of a goal unit to be constant, ignores economies of scale, which
favour large newcomers further~\citep{arnosti2019itcs}, and counts only electricity as the owners' cost; the wear of
their devices, left out, would raise that cost and make the condition harder to meet.
\end{provblock}

\section{Conclusion}\label{sec:conclusion}
\begin{provblock}
Bitcoin was meant to give one vote per processor, and ordinary computers left it anyway. Money alone did not push them
out; hardware that makes each dollar buy a million times more work did. This paper shows that the kind of work decides
how large that multiplier can grow. Under a search, every extra hashing circuit shortens the race, and the multiplier
has no ceiling. Under a sequence, extra hardware only runs more evaluations side by side; one evaluation finishes no
sooner than its fastest step allows, and that speed costs energy.

The measurements bear this out. A dollar buys about a million times more proof of work on the best mining machines
than on an ordinary core, but only 2 to 8 times more on the best VDF hardware, and the dedicated VDF chip built in 2023
stayed within the limit the model predicted. A laptop that people already own is priced out of proof of work and is
the cheapest way to take part under a VDF. Matching 10{,}000 such owners costs a newcomer little more than a dollar a
year under proof of work, and about \$990{,}000 a year under a VDF. Under a VDF, one processor is again worth about one
vote, within a factor of two to four; under proof of work, one machine is worth a hundred million.

A sequence does not stop money from buying more machines. That channel belongs to the protocol, which must make
identities costly, keep the contest proportional, so that twice the speed brings twice the wins and not all of them,
and bind each evaluation to one identity. Measuring the energy of dedicated VDF hardware, and building such a protocol,
are the natural next steps. What a sequence offers is narrower and, for openness, more basic: it largely takes away
the multiplier that pushed ordinary computers out of proof of work.
\end{provblock}

\section*{Data availability}
The data and code that support the findings of this study are openly available in Zenodo at
\url{https://doi.org/10.5281/zenodo.25387542}. They include the processed benchmark data, the results of Experiment
E1, and the scripts that compute every ratio and draw every figure. The underlying public sources are cited in the
text.

\section*{Declaration of generative AI and AI-assisted technologies in the writing process}
During the preparation of this work the authors used Claude (Anthropic), ChatGPT (OpenAI) and Cursor in order to edit
and restructure the text, check derivations, and write analysis and plotting scripts. After using these tools, the
authors reviewed and edited the content as needed and take full responsibility for the content of the publication.

\section*{Acknowledgements}
This contribution results from the Horizon Europe funded project RETIME -- Urban Adaptation and Alert Solutions for a
TIMEly (Re) Action, co-funded by the European Union under Grant Agreement No.~101147113.

\if\ElsFallback1 \bibliographystyle{plainnat}\else \bibliographystyle{elsarticle-num}\fi
\bibliography{refs}

\begin{thebibliography}{59}
\providecommand{\natexlab}[1]{#1}
\providecommand{\url}[1]{\texttt{#1}}
\expandafter\ifx\csname urlstyle\endcsname\relax
  \providecommand{\doi}[1]{doi: #1}\else
  \providecommand{\doi}{doi: \begingroup \urlstyle{rm}\Url}\fi

\bibitem[Alsabah and Capponi(2021)]{alsabah2021pitfalls}
Humoud Alsabah and Agostino Capponi.
\newblock Pitfalls of {Bitcoin}'s proof-of-work: {R\&D} arms race and mining
  centralization, 2021.
\newblock SSRN working paper, revised June 2021.

\bibitem[{Amazon Web Services}(2026)]{aws2026pricing}
{Amazon Web Services}.
\newblock Amazon {EC2} spot and on-demand prices, c6a, us-east-1, 2026.
\newblock Spot price feed \url{https://spot-price.s3.amazonaws.com/spot.js} and
  On-Demand price list
  \url{https://pricing.us-east-1.amazonaws.com/offers/v1.0/aws/AmazonEC2/current/us-east-1/index.csv},
  accessed 18 December 2026.

\bibitem[{AMD}(2022)]{amd7950x}
{AMD}.
\newblock {AMD Ryzen 9 7950X} desktop processor, product specifications.
\newblock
  \url{https://www.amd.com/en/products/processors/desktops/ryzen/7000-series/amd-ryzen-9-7950x.html},
  2022.
\newblock Accessed 25 November 2026.

\bibitem[Arnosti and Weinberg(2019)]{arnosti2019itcs}
Nick Arnosti and S.~Matthew Weinberg.
\newblock Bitcoin: A natural oligopoly.
\newblock In \emph{10th Innovations in Theoretical Computer Science Conference
  (ITCS 2019)}, volume 124 of \emph{LIPIcs}, 2019.
\newblock \doi{10.4230/LIPIcs.ITCS.2019.5}.

\bibitem[Arnosti and Weinberg(2022)]{arnosti2022mgmt}
Nick Arnosti and S.~Matthew Weinberg.
\newblock Bitcoin: A natural oligopoly.
\newblock \emph{Management Science}, 68\penalty0 (7):\penalty0 4755--4771,
  2022.

\bibitem[Bagaria et~al.(2019)Bagaria, Dembo, Kannan, Oh, Tse, Viswanath, Wang,
  and Zeitouni]{bagaria2019pos}
Vivek Bagaria, Amir Dembo, Sreeram Kannan, Sewoong Oh, David Tse, Pramod
  Viswanath, Xuechao Wang, and Ofer Zeitouni.
\newblock Proof-of-stake longest chain protocols: Security vs predictability,
  2019.
\newblock arXiv:1910.02218.

\bibitem[Baig et~al.(2025)Baig, G{\"u}nther, and Pietrzak]{baig2025multiple}
Mirza~Ahad Baig, Christoph~U. G{\"u}nther, and Krzysztof Pietrzak.
\newblock Nakamoto consensus from multiple resources.
\newblock In \emph{7th Conference on Advances in Financial Technologies (AFT
  2025)}, volume 354 of \emph{LIPIcs}, 2025.
\newblock \doi{10.4230/LIPIcs.AFT.2025.16}.

\bibitem[Biryukov and Khovratovich(2016)]{biryukov2016egalitarian}
Alex Biryukov and Dmitry Khovratovich.
\newblock Egalitarian computing.
\newblock In \emph{USENIX Security}, 2016.

\bibitem[Biryukov et~al.(2016)Biryukov, Dinu, and
  Khovratovich]{biryukov2016argon2}
Alex Biryukov, Daniel Dinu, and Dmitry Khovratovich.
\newblock {Argon2}: New generation of memory-hard functions for password
  hashing and other applications.
\newblock In \emph{IEEE European Symposium on Security and Privacy (EuroS\&P)},
  pages 292--302. IEEE, 2016.

\bibitem[Boneh et~al.(2018)Boneh, Bonneau, B{\"u}nz, and Fisch]{boneh2018vdf}
Dan Boneh, Joseph Bonneau, Benedikt B{\"u}nz, and Ben Fisch.
\newblock Verifiable delay functions.
\newblock In \emph{CRYPTO}, 2018.

\bibitem[Buterin(2018)]{ethresearch2018vdfattacks}
Vitalik Buterin.
\newblock Verifiable delay functions and attacks, 2018.
\newblock Ethereum Research forum (ethresear.ch), 27 June 2018.

\bibitem[{Cambridge Centre for Alternative Finance}(2026)]{cbeci2026hardware}
{Cambridge Centre for Alternative Finance}.
\newblock Cambridge bitcoin electricity consumption index: {SHA}-256 mining
  hardware list.
\newblock \url{http://sha256.cbeci.org}, 2026.
\newblock 189 devices with release date, hash rate and power; accessed 27
  November 2026.

\bibitem[Capponi et~al.(2023)Capponi, {\'O}lafsson, and
  Alsabah]{capponi2023mining}
Agostino Capponi, Sveinn {\'O}lafsson, and Humoud Alsabah.
\newblock Proof-of-work cryptocurrencies: Does mining technology undermine
  decentralization?
\newblock \emph{Management Science}, 69\penalty0 (11):\penalty0 6455--6481,
  2023.

\bibitem[Chen et~al.(2017)Chen, Xu, Shah, Gao, Lu, and Shi]{chen2017poet}
Lin Chen, Lei Xu, Nolan Shah, Zhimin Gao, Yang Lu, and Weidong Shi.
\newblock On security analysis of proof-of-elapsed-time ({PoET}).
\newblock In \emph{Stabilization, Safety, and Security of Distributed Systems
  (SSS 2017)}, volume 10616 of \emph{LNCS}, pages 282--297. Springer, 2017.
\newblock \doi{10.1007/978-3-319-69084-1_19}.

\bibitem[{Chia Network}(2023)]{chia2023asic}
{Chia Network}.
\newblock We're going to ludicrous speed: {ASIC} timelords.
\newblock \url{https://www.chia.net/2023/10/26/were-going-to-ludicrous-speed/},
  2023.
\newblock 26 October 2023; accessed 30 November 2026.

\bibitem[{Chia Network}(2024)]{chia2024asiclog}
{Chia Network}.
\newblock {ASIC} timelord log spam and output error, issue 17863.
\newblock \url{https://github.com/Chia-Network/chia-blockchain/issues/17863},
  2024.
\newblock 12 April 2024; hardware log lines report about $1.02\times10^6$
  iterations per second per engine.

\bibitem[{Chia Network}(2026{\natexlab{a}})]{chiadocs2026timelords}
{Chia Network}.
\newblock Timelords.
\newblock Chia documentation,
  \url{https://docs.chia.net/chia-blockchain/architecture/timelords/},
  2026{\natexlab{a}}.
\newblock Accessed 30 November 2026.

\bibitem[{Chia Network}(2026{\natexlab{b}})]{chiavdf2026asic}
{Chia Network}.
\newblock chiavdf: {README\_ASIC} and pull request 432, {ASIC} timelord
  operations guide.
\newblock \url{https://github.com/Chia-Network/chiavdf}, 2026{\natexlab{b}}.
\newblock Accessed 30 November 2026.

\bibitem[Cohen and Pietrzak(2018)]{cohen2018simple}
Bram Cohen and Krzysztof Pietrzak.
\newblock Simple proofs of sequential work.
\newblock In \emph{Advances in Cryptology -- EUROCRYPT 2018}, volume 10821 of
  \emph{LNCS}, pages 451--467. Springer, 2018.
\newblock \doi{10.1007/978-3-319-78375-8_15}.

\bibitem[Cohen and Pietrzak(2019)]{cohen2019chia}
Bram Cohen and Krzysztof Pietrzak.
\newblock The {Chia} network blockchain, 2019.
\newblock Chia Network white paper.

\bibitem[Cong et~al.(2021)Cong, He, and Li]{cong2021pools}
Lin~William Cong, Zhiguo He, and Jiasun Li.
\newblock Decentralized mining in centralized pools.
\newblock \emph{The Review of Financial Studies}, 34\penalty0 (3), 2021.

\bibitem[de~Vries and Stoll(2021)]{devries2021ewaste}
Alex de~Vries and Christian Stoll.
\newblock Bitcoin's growing e-waste problem.
\newblock \emph{Resources, Conservation and Recycling}, 175:\penalty0 105901,
  2021.
\newblock \doi{10.1016/j.resconrec.2021.105901}.

\bibitem[Dikshit et~al.(2025)Dikshit, Emami, Sedlmeir, and
  Fridgen]{dikshit2025sok}
Pratyush Dikshit, Ashkan Emami, Johannes Sedlmeir, and Gilbert Fridgen.
\newblock {SoK}: Is proof-of-useful-work really useful?
\newblock Cryptology ePrint Archive, Paper 2025/1814, 2025.

\bibitem[Drake(2018)]{drake2018minimal}
Justin Drake.
\newblock Minimal {VDF} randomness beacon, 2018.
\newblock Ethereum Research forum.

\bibitem[Dreslinski et~al.(2010)Dreslinski, Wieckowski, Blaauw, Sylvester, and
  Mudge]{dreslinski2010ntc}
Ronald~G. Dreslinski, Michael Wieckowski, David Blaauw, Dennis Sylvester, and
  Trevor Mudge.
\newblock Near-threshold computing: Reclaiming {Moore}'s law through energy
  efficient integrated circuits.
\newblock \emph{Proceedings of the IEEE}, 98\penalty0 (2):\penalty0 253--266,
  2010.

\bibitem[Dwork and Naor(1993)]{dwork1992pricing}
Cynthia Dwork and Moni Naor.
\newblock Pricing via processing or combatting junk mail.
\newblock In \emph{Advances in Cryptology -- CRYPTO '92}, volume 740 of
  \emph{LNCS}, pages 139--147. Springer, 1993.
\newblock \doi{10.1007/3-540-48071-4_10}.

\bibitem[Dziembowski et~al.(2015)Dziembowski, Faust, Kolmogorov, and
  Pietrzak]{dziembowski2015pos}
Stefan Dziembowski, Sebastian Faust, Vladimir Kolmogorov, and Krzysztof
  Pietrzak.
\newblock Proofs of space.
\newblock In \emph{Advances in Cryptology -- CRYPTO 2015}, volume 9216 of
  \emph{LNCS}, pages 585--605. Springer, 2015.
\newblock \doi{10.1007/978-3-662-48000-7_29}.

\bibitem[Gencer et~al.(2018)Gencer, Basu, Eyal, van Renesse, and
  Sirer]{gencer2018decentralization}
Adem~Efe Gencer, Soumya Basu, Ittay Eyal, Robbert van Renesse, and Emin~G{\"u}n
  Sirer.
\newblock Decentralization in {Bitcoin} and {Ethereum} networks.
\newblock In \emph{Financial Cryptography and Data Security (FC 2018)}, volume
  10957 of \emph{LNCS}, pages 439--457. Springer, 2018.

\bibitem[Han et~al.(2020)Han, Lin, and Yu]{han2020randchain}
Runchao Han, Haoyu Lin, and Jiangshan Yu.
\newblock {RandChain}: A scalable and fair decentralised randomness beacon,
  2020.
\newblock IACR ePrint 2020/1033.

\bibitem[Jia(2008)]{jia2008ratio}
Hao Jia.
\newblock A stochastic derivation of the ratio form of contest success
  functions.
\newblock \emph{Public Choice}, 135\penalty0 (3--4):\penalty0 125--130, 2008.

\bibitem[Jiang et~al.(2026)Jiang, Ling, Cao, Wang, Gao, and
  Ding]{jiang2026povd}
Rui Jiang, Xintong Ling, Bin Cao, Jiaheng Wang, Xiqi Gao, and Zhi Ding.
\newblock {PoVD}: Efficient consensus protocol based on verifiable delay
  function, 2026.
\newblock arXiv:2609.21627.

\bibitem[Kwon et~al.(2019)Kwon, Liu, Kim, Song, and Kim]{kwon2019impossibility}
Yujin Kwon, Jian Liu, Minjeong Kim, Dawn Song, and Yongdae Kim.
\newblock Impossibility of full decentralization in permissionless blockchains.
\newblock In \emph{ACM AFT}, 2019.

\bibitem[Long and Wei(2019)]{long2019vdp}
Jieyi Long and Ribao Wei.
\newblock Nakamoto consensus with verifiable delay puzzle, 2019.
\newblock arXiv:1908.06394.

\bibitem[Magaki et~al.(2016)Magaki, Khazraee, Gutierrez, and
  Taylor]{magaki2016asicclouds}
Ikuo Magaki, Moein Khazraee, Luis~Vega Gutierrez, and Michael~Bedford Taylor.
\newblock {ASIC} clouds: Specializing the datacenter.
\newblock In \emph{ACM/IEEE 43rd Annual International Symposium on Computer
  Architecture (ISCA)}, pages 178--190, 2016.
\newblock \doi{10.1109/ISCA.2016.25}.

\bibitem[Mahmoody et~al.(2013)Mahmoody, Moran, and Vadhan]{mahmoody2013posw}
Mohammad Mahmoody, Tal Moran, and Salil Vadhan.
\newblock Publicly verifiable proofs of sequential work.
\newblock In \emph{Proceedings of the 4th Conference on Innovations in
  Theoretical Computer Science (ITCS)}, pages 373--388. ACM, 2013.

\bibitem[Maleki et~al.(2026)Maleki, Sainz, Legarda, and
  Santos-Grueiro]{bic2026}
Homayoun Maleki, Nekane Sainz, Jon Legarda, and Igor Santos-Grueiro.
\newblock Beyond identity creation: Bilinear sybil cost in identities and time,
  2026.
\newblock arXiv:2611.06268.

\bibitem[{mempool.space}(2026)]{mempool2026pools}
{mempool.space}.
\newblock Mining dashboard: Pool ranking, 2026.
\newblock \url{https://mempool.space/mining}; one-month window ending 18
  December 2026 (block 980,664), accessed that day.

\bibitem[Miller et~al.(2015)Miller, Kosba, Katz, and
  Shi]{miller2015nonoutsourceable}
Andrew Miller, Ahmed Kosba, Jonathan Katz, and Elaine Shi.
\newblock Nonoutsourceable scratch-off puzzles to discourage {Bitcoin} mining
  coalitions.
\newblock In \emph{ACM CCS}, 2015.

\bibitem[{MiningNow}(2026)]{s23retail2026}
{MiningNow}.
\newblock Antminer {S23 Hyd} (580\,{TH/s}): retailer price listings.
\newblock
  \url{https://miningnow.com/asic-miner/bitmain-antminer-s23-hyd-580th-s/},
  2026.
\newblock Accessed 27 November 2026.

\bibitem[Mirkin et~al.(2024)Mirkin, Zhou, Eyal, and Zhang]{mirkin2024sprints}
Michael Mirkin, Lulu Zhou, Ittay Eyal, and Fan Zhang.
\newblock Sprints: Intermittent blockchain {PoW} mining.
\newblock In \emph{33rd USENIX Security Symposium}, 2024.

\bibitem[Motepalli and Jacobsen(2022)]{motepalli2022delay}
Shashank Motepalli and Hans-Arno Jacobsen.
\newblock Decentralizing permissioned blockchain with delay towers, 2022.
\newblock arXiv:2203.09714.

\bibitem[Nakamoto(2008)]{nakamoto2008bitcoin}
Satoshi Nakamoto.
\newblock Bitcoin: A peer-to-peer electronic cash system, 2008.

\bibitem[{OpenBenchmarking.org}(2026)]{openbenchmarking2026chiavdf}
{OpenBenchmarking.org}.
\newblock Chia blockchain {VDF} test profile \texttt{pts/chia-vdf}: public
  results and per-processor averages, options ``square assembly optimized'' and
  ``square plain c++''.
\newblock \url{https://openbenchmarking.org/test/pts/chia-vdf}, 2026.
\newblock Accessed 25 November 2026.

\bibitem[Orlicki(2020)]{vixify2020}
Jos{\'e}~I. Orlicki.
\newblock Fair proof-of-stake using {VDF+VRF} consensus, 2020.
\newblock arXiv:2008.10189.

\bibitem[Pietrzak(2019)]{pietrzak2019simple}
Krzysztof Pietrzak.
\newblock Simple verifiable delay functions.
\newblock In \emph{ITCS}, 2019.

\bibitem[Ren and Devadas(2017)]{ren2017bandwidth}
Ling Ren and Srinivas Devadas.
\newblock Bandwidth hard functions for {ASIC} resistance.
\newblock In \emph{TCC}, 2017.

\bibitem[Rivest et~al.(1996)Rivest, Shamir, and Wagner]{rivest1996timelock}
Ronald~L. Rivest, Adi Shamir, and David~A. Wagner.
\newblock Time-lock puzzles and timed-release crypto.
\newblock Technical Report MIT/LCS/TR-684, MIT Laboratory for Computer Science,
  1996.

\bibitem[Romiti et~al.(2019)Romiti, Judmayer, Zamyatin, and
  Haslhofer]{romiti2019pools}
Matteo Romiti, Aljosha Judmayer, Alexei Zamyatin, and Bernhard Haslhofer.
\newblock A deep dive into {Bitcoin} mining pools: An empirical analysis of
  mining shares.
\newblock arXiv:1905.05999, 2019.

\bibitem[Rupp(2022)]{rupp2022trend}
Karl Rupp.
\newblock Microprocessor trend data.
\newblock GitHub repository,
  \url{https://github.com/karlrupp/microprocessor-trend-data}, file
  newdata.txt, 2022.
\newblock CC BY 4.0; accessed 10 December 2026.

\bibitem[Ryan(2018)]{ryan2018notpow}
Danny Ryan.
\newblock {VDFs} are not proof of work, 2018.
\newblock Medium blog post, 23 July 2018.

\bibitem[Sakurai and Newton(1990)]{sakurai1990alpha}
Takayasu Sakurai and A.~Richard Newton.
\newblock Alpha-power law {MOSFET} model and its applications to {CMOS}
  inverter delay and other formulas.
\newblock \emph{IEEE Journal of Solid-State Circuits}, 25\penalty0
  (2):\penalty0 584--594, 1990.

\bibitem[Suresh et~al.(2022)Suresh, Katta, Rajagopalan, Zhou, Patel, Rakha,
  Gopalakrishna, Mathew, Hukkoo, et~al.]{bonanzamine2022}
Vikram~B. Suresh, Chandra~S. Katta, Srinivasan Rajagopalan, Tao~Z. Zhou,
  Amit~Kumar Patel, Raju Rakha, Nikhil~Krishna Gopalakrishna, Sanu Mathew, Ajat
  Hukkoo, et~al.
\newblock {Bonanza Mine}: an ultra-low-voltage energy-efficient {Bitcoin}
  mining {ASIC}.
\newblock In \emph{IEEE International Solid-State Circuits Conference (ISSCC)},
  2022.
\newblock \doi{10.1109/ISSCC42614.2022.9731547}.

\bibitem[Taylor(2017)]{taylor2017evolution}
Michael~Bedford Taylor.
\newblock The evolution of {Bitcoin} hardware.
\newblock \emph{Computer}, 50\penalty0 (9):\penalty0 58--66, 2017.

\bibitem[{VDF Alliance}(2019)]{vdfalliance2019fpga}
{VDF Alliance}.
\newblock {FPGA} competition round 1 results and announcements, 2019.
\newblock vdfalliance.org, 2019.

\bibitem[Wesolowski(2019)]{wesolowski2019efficient}
Benjamin Wesolowski.
\newblock Efficient verifiable delay functions.
\newblock In \emph{EUROCRYPT}, 2019.

\bibitem[Xiong et~al.(2025)Xiong, Yang, Wang, and Dong]{xiong2025povf}
Chenxi Xiong, Ting Yang, Yu~Wang, and Bing Dong.
\newblock {PoVF}: Empowering decentralized blockchain systems with verifiable
  function consensus.
\newblock \emph{Computer Networks}, 259:\penalty0 111092, 2025.
\newblock \doi{10.1016/j.comnet.2025.111092}.

\bibitem[Zhang et~al.(2026)Zhang, Ran, Huang, Zuo, Duan, Pan, Wang, and
  Wang]{posw2026survey}
Jingjing Zhang, Yinxia Ran, Xiuju Huang, Cong Zuo, Junke Duan, Yun Pan, Licheng
  Wang, and Jingtao Wang.
\newblock A survey on proof of sequential work: Development, security analysis,
  and application prospects.
\newblock \emph{Entropy}, 28\penalty0 (1):\penalty0 33, 2026.

\bibitem[Zhu et~al.(2022)Zhu, Tian, Li, and Wang]{zhu2022lowlatency}
Danyang Zhu, Jing Tian, Minghao Li, and Zhongfeng Wang.
\newblock Low-latency hardware architecture for {VDF} evaluation in class
  groups, 2022.
\newblock Cryptology ePrint Archive, Paper 2022/755.

\bibitem[Zhu et~al.(2023)Zhu, Zhang, Ou, Tian, and Wang]{zhu2023squaring}
Danyang Zhu, Rongrong Zhang, Lun Ou, Jing Tian, and Zhongfeng Wang.
\newblock Low-latency design and implementation of the squaring in class groups
  for verifiable delay function using redundant representation.
\newblock \emph{IACR Transactions on Cryptographic Hardware and Embedded
  Systems}, 2023\penalty0 (1):\penalty0 438--462, 2023.

\end{thebibliography}

\end{document}